\documentclass[twocolumn,10pt,a4paper]{article}
\usepackage[margin=1.9cm]{geometry}

\usepackage{amsmath, amssymb, amsthm}
\usepackage{cite}
\usepackage{bm}
\usepackage{booktabs}
\usepackage{graphicx}
\usepackage{tabularx}
\usepackage{array}
\usepackage{placeins}
\usepackage{caption}
\usepackage{subcaption}
\usepackage[colorlinks=true,linkcolor=blue,citecolor=blue,urlcolor=blue]{hyperref}


\newcommand{\BS}{\hat{\mathcal B}}

\newcommand{\figimg}[2]{%
  \IfFileExists{#1}{\includegraphics[width=#2]{#1}}%
  {\fbox{\parbox[c][3.2cm][c]{#2}{\centering\ttfamily\scriptsize
   [image not found]\\[2pt]\detokenize{#1}}}}}

\theoremstyle{plain}
\newtheorem{theorem}{Theorem}
\newtheorem{proposition}[theorem]{Proposition}

\theoremstyle{remark}

\begin{document}

\twocolumn[
{\centering
{\LARGE\bfseries Magnetic Eigenfields of Bound Electrons: Spectral Theory and Two Simple Model Systems\par}
\vspace{8pt}
{\large E.~Faghihifar \quad R.~J.~F.~Berger$^{*}$\par}
\vspace{5pt}
{\small Department of Chemistry and Physics of Materials, Paris Lodron University of Salzburg (PLUS),\par
Jakob-Haringer-Stra\ss e 2A, 5020 Salzburg, Austria\par
$^{*}$Corresponding author: \href{mailto:raphael.berger@plus.ac.at}{raphael.berger@plus.ac.at}\par}
\vspace{12pt}
}
\noindent{\bfseries Abstract.}\quad We formulate the static electronic magnetic response to spatially varying magnetic fields in terms of a linear field-to-field operator, $\hat{\Gamma}=\mu_0\BS\hat{J}\BS$, composed of the current-response operator $\hat{J}$ and the inverse-curl (Biot--Savart) operator $\BS$. We investigate its spectral properties for an electron confined to two exactly separable model systems: a disc, representing the cross-section of a translationally invariant cylinder, and a ball. On the respective field spaces where $\hat{\Gamma}$ is compact and self-adjoint, its nonzero spectrum is discrete. For the one-electron ground states considered here, all eigenvalues are nonpositive. In both geometries, we obtain two families of magnetic eigenfields, one vanishing outside the potential well and the other admitting nonzero exterior fields. An axial homogeneous applied field couples exclusively to the in-plane current family in the disc and to the toroidal current family in the ball. More generally, for spatially localized three-dimensional systems, homogeneous magnetic fields couple only to eigenmodes with nonvanishing magnetic dipole moments. The present work establishes a framework for the spectral analysis of molecular magnetic response in terms of intrinsic spatial response modes beyond the scope of conventional homogeneous-field response theory.
\vspace{14pt}
]
\section{Introduction}
\label{sec:intro}

In theoretical chemistry, molecular magnetic response is conventionally formulated in terms of a weak, spatially uniform applied magnetic field, $\mathbf B_{\rm ext}=\mathrm{const.}$ (a ``homogeneous magnetic field'').\cite{Ramsey1950,Ramsey1952} Derived quantities such as magnetizability, nuclear magnetic shielding, and the induced current density are commonly obtained by perturbation theory in the applied field.\cite{Wolinski1990,Helgaker1999,Lazzeretti2000,HelgakerBook}

The restriction to spatially constant magnetic fields, however, leaves the response to spatial variations of the applied field outside its scope. As we show below, in spatially localized three-dimensional systems, homogeneous magnetic fields couple only to magnetic response eigenmodes with nonvanishing magnetic dipole moments.

Extensions to nonuniform fields have been developed in the context of molecular anapole susceptibilities; \cite{TellgrenFliegl2013,SenTellgren2018} and Sen and Tellgren\cite{SenTellgren2021} have shown that a spectral analysis of a six-dimensional magnetic susceptibility supertensor can reveal paramagnetic response channels in molecules that respond diamagnetically to homogeneous fields. Their perturbation space comprises a uniform field and the antisymmetric part of its first spatial derivative.

A more general description is afforded by the linear map $\mathbf B_{\rm ext}\mapsto\mathbf B_{\rm ind}$ between applied and induced magnetic fields. In the functional approach to microscopic electrodynamics, Starke and Schober\cite{StarkeSchober2015,StarkeSchober2016} have established the relation between this magnetic field-to-field response and the microscopic current response, as well as its connection to the second functional derivative of the electronic energy. A closely related choice of magnetic field space occurs in Tellgren's Maxwell--Schr\"odinger formulation,\cite{Tellgren2018MDFT} in which the internal magnetic field is determined variationally. In the electric case, the spectral decomposition of the microscopic dielectric operator has been investigated by Wilson and co-workers,\cite{WilsonGygiGalli2008, WilsonLuGygiGalli2009} providing a methodological precedent for the present work. Spectral analyses of molecular density-response kernels have also been pursued in conceptual density functional theory.\cite{Senet2020}

Although these works establish important aspects of microscopic electromagnetic response and provide precedents for its spectral analysis, the spectrum of the full spatial orbital magnetic response operator for bound electrons appears to remain unexplored. Here, this spectrum is our principal object of investigation.

In the linear-response regime, we write
\begin{equation}
  \mathbf B_{\rm ind}=\hat\Gamma\mathbf B_{\rm ext},
  \qquad
  \hat\Gamma\mathbf B_n=\lambda_n\mathbf B_n.
  \label{eq:intro_eigenproblem}
\end{equation}
The eigenfields $\mathbf B_n$ are thus spatial magnetic field distributions for which the induced field reproduces the applied field up to a scalar factor $\lambda_n$. Unlike the diagonalization of a finite-dimensional susceptibility tensor associated with prescribed perturbation parameters, this eigenproblem is formulated on a space of spatially varying magnetic fields, equipped with the magnetic-energy inner product. The present work develops the operator explicitly from stationary quantum-mechanical perturbation theory and investigates its spectral and spatial structure for bound electrons. We restrict ourselves to the nonrelativistic orbital response to static fields, without magnetic self-field feedback.

Rather than starting with a realistic molecule, we consider a single spin-free electron confined by infinite potential walls in two exactly separable settings: a two-dimensional disc, interpreted as the cross-section of a translationally invariant cylinder, and a three-dimensional ball. These models are chosen for mathematical tractability rather than chemical realism. These simple geometries allow us to study the characteristic shapes of the magnetic eigenfields and their associated currents, their magnetization energies, and the relationship between their symmetry and spatial properties before extending the framework to realistic molecular systems.

The two-dimensional disc-confined system is constructed by imposing translational invariance along the third spatial direction. All field quantities are independent of that coordinate, and magnetic field energies are understood per unit length. This differs from a particle confined to a plane but interacting with unrestricted three-dimensional electromagnetic fields. The comparison of the disc and the ball allows us to identify properties of the response operator specific to the two-dimensional reduction.

\section{Theoretical Part}
\label{sec:operator}
\subsection{The current response operator}

The construction is common to both geometries and can be generalized to molecular many-electron systems. Let $\Omega$ be the well, and let $\psi_n$, $E_n$ be the Dirichlet bound states of $\hat H_0=-\tfrac{\hbar^2}{2m}\nabla^2$ on $\Omega$, with $\psi_0$, $E_0$ the ground state, where $\psi_0$ is chosen real and positive in the interior (see \eqref{eq:ground_disc} and \eqref{eq:psi0_ball}). For the disc and the ball these states are products of (spherical) Bessel functions and angular harmonics, smooth up to the boundary; in particular they are bounded and have square-integrable gradients.
\label{sec:linear_response}
An external magnetic field $\mathbf B =  \nabla\times\mathbf A$ (with vector potential $\mathbf A$ in Coulomb gauge ($\nabla\cdot\mathbf A=0$)) enters the Hamiltonian through minimal coupling ($\hat{\mathbf p} \to \hat{\mathbf p}+e\mathbf A$),
\begin{equation}\label{eq:Hmin}
    \hat H[\mathbf A]=\frac{1}{2m}\bigl(\hat{\mathbf p}+e\mathbf A\bigr)^2+V
    =\hat H_0+\hat H^{(1)}+\hat H^{(2)},
\end{equation}
with $\hat H^{(1)}=\tfrac{e}{2m}(\hat{\mathbf p}\cdot\mathbf A+\mathbf A\cdot\hat{\mathbf p})$ first order in the field and $\hat H^{(2)}=\tfrac{e^2}{2m}|\mathbf A|^2$ second order, and with $\hat{\mathbf p}:=-i\hbar\nabla$ the momentum operator. Denote by $E[\mathbf A]$ the ground-state energy of $\hat H[\mathbf A]$. The induced current density is then obtained as the functional derivative $\mathbf J[\mathbf A]:=-\delta E[\mathbf A]/\delta\mathbf A$ \cite{LandauQM}. We shall also need the orbital angular momentum operator $\hat{\mathbf L}:=\mathbf{r}\times\hat{\mathbf p}$, the generator of rotations, and in particular its $z$-component
\begin{equation}\label{eq:Lz_def}
    \hat L_z:=(\mathbf{r}\times\hat{\mathbf p})\cdot\hat{\mathbf z}=-i\hbar(x\partial_y-y\partial_x),
\end{equation}
which is $-i\hbar\partial_\theta$ in plane polar coordinates ($r,\theta$) and $-i\hbar\partial_\varphi$ in spherical ones ($r,\theta,\varphi$). For a homogeneous field $\mathbf B=B_0\hat{\mathbf z}$, the symmetric-gauge vector potential $\mathbf A=\tfrac12\mathbf B\times\mathbf r$ gives $\hat H^{(1)}=\tfrac{eB_0}{2m}\hat L_z$.

Perturbation theory to second order in $\mathbf A$ gives
\begin{equation}\label{eq:E2}
    E[\mathbf A]
    = E_0 + E^{(2)}[\mathbf A] + O(\mathbf A^4),
\end{equation}
where
\begin{equation}\label{eq:E2def}
    E^{(2)}[\mathbf A]
    := \langle\psi_0|\hat H^{(2)}|\psi_0\rangle
    -\sum_{a\neq0}
    \frac{|\langle\psi_a|\hat H^{(1)}|\psi_0\rangle|^2}
         {E_a-E_0}.
\end{equation}
The first-order contribution $E^{(1)}=\langle\psi_0|\hat H^{(1)}|\psi_0\rangle$ vanishes by time-reversal symmetry. More generally, since $E[\mathbf A]=E[-\mathbf A]$, all odd-order terms in the perturbation expansion vanish.

The quadratic contribution $E^{(2)}[\mathbf A]$ thus constitutes the leading field-induced energy correction, which we refer to as the magnetization energy.

A criterion for the magnitude of $\mathbf A$ ensuring that the first-order correction to $\psi_0$ remains small is given in the following proposition, with its proof provided in the Appendix.

\begin{proposition}[Bound on the first-order wavefunction correction]\label{prop:validity}
Let $\mathbf A\in L^2(\Omega)^3$ with $\nabla\cdot\mathbf A=0$, and $\Delta:=\min_{a\neq0}E_a-E_0>0$. Then the first-order correction to $\psi_0$ satisfies
\begin{equation}
    \|\Psi^{(1)}\|\le\frac{e\hbar\,\|\nabla\psi_0\|_\infty}{m\Delta}\,\|\mathbf A\|_{L^2(\Omega)},
\end{equation}
so it stays small, $\|\Psi^{(1)}\|\ll1$, if $\|\mathbf A\|_{L^2(\Omega)}\ll m\Delta/(e\hbar\|\nabla\psi_0\|_\infty)$.
\end{proposition}

Differentiating term by term yields two contributions. The quadratic term gives the local \emph{diamagnetic} current, depending on $\mathbf A$ only at the same point; the sum-over-states term gives the nonlocal \emph{paramagnetic} current, depending on the field through overlaps with the excited-state currents. Writing
\begin{equation}\label{eq:jbn}
    {\mathbf{j}}_{n}:=\psi_n\nabla\psi_0-\psi_0\nabla\psi_n,
\end{equation}
for the transition current between the ground state and excited state $n$, the result is $\hat{J}=\hat{J}_d+\hat{J}_p$ with
\begin{align}
    \hat{J}_d\mathbf A&=-\frac{e^2}{m}\,|\psi_0|^2\,\mathbf A ,
    \label{eq:Jd_op}\\
    \hat{J}_p\mathbf A&=\frac12\Bigl(\frac{e\hbar}{m}\Bigr)^{\!2}
    \sum_{a\neq0}\frac{\mathbf{j}_{a}\,
    \langle\mathbf{j}_{a},\mathbf A\rangle}{E_a-E_0} .
    \label{eq:Jp_op}
\end{align}
Here
\begin{equation}
    \langle\mathbf f,\mathbf g\rangle\equiv
        \int_{\mathbb R^d}\overline{\mathbf f(\mathbf r)}\cdot\mathbf g(\mathbf r)\,d^dr
\end{equation}
denotes the $L^2$ inner product of vector fields, with $d$ the spatial dimension of the well, $d=2$ for the disc and $d=3$ for the ball. The term $\hat J_d$ is multiplication by the real function $|\psi_0|^2$, hence self-adjoint. Each term of $\hat J_p$ sends $\mathbf g$ to $\mathbf v\langle\mathbf v,\mathbf g\rangle$ for some fixed $\mathbf v$, and $\langle\mathbf f,\mathbf v\langle\mathbf v,\mathbf g\rangle\rangle=\langle\mathbf f,\mathbf v\rangle\langle\mathbf v,\mathbf g\rangle=\langle\mathbf v\langle\mathbf v,\mathbf f\rangle,\mathbf g\rangle$, so it is self-adjoint. So $\hat J=\hat J_d+\hat J_p$ is self-adjoint. The physical current also satisfies the usual conservation law; the proof is given in the Appendix.

\begin{proposition}[The induced current is divergence-free]\label{prop:div_free}
$\nabla\cdot(\hat J\mathbf A)=0$ for every $\mathbf A\in L^2(\Omega)^3$ with $\nabla\cdot\mathbf A\in L^2(\Omega)$.
\end{proposition}

\subsection{The magnetic response field and the eigenproblem}
\label{sec:magnetostatics}

The two field relations $\nabla\times\mathbf A=\mathbf B$ and $\nabla\times\mathbf B=\mu_0\mathbf J$ are inverted by the inverse-curl (Biot--Savart) operator,

\begin{equation}\label{eq:BS}
    \BS\mathbf G(\mathbf{r})=-\frac{1}{2(d-1)\pi}\int
    \frac{(\mathbf{r}-\mathbf{r}')\times\mathbf G(\mathbf{r}')}
    {|\mathbf{r}-\mathbf{r}'|^{d}}\,d^dr'.
\end{equation}
For $d=3$ the integral converges for almost every $\mathbf r$ whenever $\mathbf G\in L^2(\mathbb R^3)$, as the proof of Proposition~\ref{prop:bounded} shows; for $d=2$ we use it for square-integrable $\mathbf G$ that vanish outside a bounded set. Where it converges, $\nabla\times(\BS\mathbf G)=\mathbf G$ and $\nabla\cdot(\BS\mathbf G)=0$ for divergence-free $\mathbf G$. Any other vector potential of $\mathbf G$ differs from $\BS\mathbf G$ by a curl-free field; in three dimensions, and for in-plane potentials in two, this field is a gradient and drives no current (Proposition~\ref{prop:gauge}). For axial potentials in two dimensions it is a constant $C\hat{\mathbf z}$, which is not a gradient; since \eqref{eq:BS} decays at infinity, and so do our solutions with zero net current (\S\ref{sec:admissibility}), $C=0$. A square-integrable field, in turn, is fixed by its current, since two different fields differ by a harmonic field in $L^2$, which is zero. We obtain our eigenfields by solving the curl relations directly, and by these two facts they are the eigenfields of $\hat\Gamma$ with $\BS$ given by \eqref{eq:BS}.

We work in the Hilbert space $L^2_\sigma(\mathbb R^d)$ of square-integrable divergence-free (solenoidal, $\sigma$) fields, with the $L^2$ inner product over $\mathbb R^d$, and call a field admissible if it lies in this space, that is, if its magnetic energy is finite.

Every field relation established so far is linear, so the whole chain from an applied field to its own induced response can be written as the action of a linear operator. The Biot--Savart operator $\BS$ gives the potential $\mathbf A=\BS\mathbf B$ of an applied field; the current-response operator $\hat J$ gives the response current derived from that potential; and $\BS$, applied once more, gives the response field $\mathbf B'$,
\begin{equation}\label{eq:chain}
    \mathbf B_{\rm ext}
    \xrightarrow{\ \BS\ }\mathbf A_{\rm ext}
    \xrightarrow{\ \hat J\ }\mathbf J_{\rm ind}
    \xrightarrow{\ \mu_0\BS\ }\mathbf B_{\rm ind}.
\end{equation}
The composition of these three linear steps is the \emph{magnetic response operator},
\begin{equation}
    \hat\Gamma:=\mu_0\BS\hat J\BS,
    \qquad
    \mathbf B_{\rm ind}=\hat\Gamma\mathbf B_{\rm ext}.
\end{equation}
carrying the applied field $\mathbf B_{\rm ext}$ directly to the induced field $\mathbf B_{\rm ind}$. Its domain $\mathcal D(\hat\Gamma)$ is the set of admissible fields $\mathbf B$ for which $\hat\Gamma\mathbf B$ is defined and again admissible, so that $\hat\Gamma$ carries finite magnetic energy to finite magnetic energy. Throughout this work, we neglect the magnetic self-field feedback, i.e., the electronic response to the induced field itself.

The kernel of \eqref{eq:BS} is symmetric: interchanging $\mathbf{r}$ and $\mathbf{r}'$ changes the sign of $(\mathbf{r}-\mathbf{r}')$, which the antisymmetry of the cross product compensates for. Hence $\langle\mathbf F,\BS\mathbf G\rangle=\langle\BS\mathbf F,\mathbf G\rangle$ whenever both sides converge, and since $\hat J$ is self-adjoint (\S\ref{sec:linear_response}), $\langle\mathbf F,\hat\Gamma\mathbf B\rangle=\mu_0\langle\BS\mathbf F,\hat J\BS\mathbf B\rangle$ is Hermitian in $\mathbf F$ and $\mathbf B$. For real fields, this symmetry expresses electromagnetic reciprocity: the magnetic response mediated by the electronic system is invariant under interchange of the source and the probe \cite{MansuripurTsai2011}.

Proposition~\ref{prop:bounded} below shows that $\hat\Gamma$ is a bounded self-adjoint operator for $d=3$, and for $d=2$ on axial fields.

Proposition~\ref{prop:compact} below shows that $\hat\Gamma$ is moreover compact for $d=3$, and for $d=2$ on axial fields $\mathbf B=B_z\hat{\mathbf z}$, in agreement with the computed spectra in \S\ref{sec:numerics}, which accumulate at zero. Compactness together with self-adjointness gives a discrete set of nonzero real eigenvalues of finite multiplicity, with zero as the only possible accumulation point. There is a complete orthonormal eigenbasis including the kernel, with
\begin{equation}\label{eq:eig_Gamma}
    \hat{\Gamma}\mathbf B_i=\lambda_i\mathbf B_i .
\end{equation}
Applying the curl to \eqref{eq:eig_Gamma} and using $\nabla\times\mathbf B_i=\mu_0\mathbf J_i$ yields the equivalent current formulation,
\begin{equation}\label{eq:eig_AJ}
    \hat{J}\mathbf A_i=\lambda_i\,\mathbf J_i,
    \qquad
    \nabla^2\mathbf A_i=-\mu_0\mathbf J_i ,
\end{equation}
which is the working form of the eigenproblem throughout the rest of the paper.

Introducing the current-to-current and potential-to-potential response operators
\begin{equation}
    \hat\Gamma_J:=\mu_0\hat J\BS^2,
    \qquad
    \hat\Gamma_A:=\mu_0\BS^2\hat J,
\end{equation}
we obtain the equivalent eigenvalue equations
\begin{equation}
    \hat\Gamma_J\mathbf J_i=\lambda_i\mathbf J_i,
    \qquad
    \hat\Gamma_A\mathbf A_i=\lambda_i\mathbf A_i.
\end{equation}
Since $\hat\Gamma_A$ is the formal adjoint of $\hat\Gamma_J$, the eigencurrents $\mathbf J_i$ and their vector potentials $\mathbf A_i$ constitute right and left eigenfunctions, respectively. On compatible operator domains, the three operators are related by the similarity transformations
\begin{equation}
    \hat\Gamma=\BS\hat\Gamma_J\BS^{-1},
    \qquad
    \hat\Gamma_A=\BS\hat\Gamma\BS^{-1}.
\end{equation}
Moreover, the symmetry of $\BS$ yields
\begin{equation}
    \langle\mathbf A_i,\mathbf J_j\rangle
    =\frac{1}{\mu_0}
     \langle\mathbf B_i,\mathbf B_j\rangle.
\end{equation}
Thus, orthogonality of the magnetic eigenfields corresponds to biorthogonality of the eigencurrents and their vector potentials. Analogous biorthogonality relations between currents and vector potentials occur in dynamo theory \cite{Hoyng1988}. The corresponding relation between charge densities and scalar potentials has been employed in the spectral analysis of the dielectric response \cite{Andersen2012}.

Once an eigencurrent supported in $\Omega$ is known, its potential on all of space follows from the free-space Green function of the operator $-\nabla^2$,
\begin{equation}\label{eq:A_global}
    \mathbf A_i(\mathbf{r})=\mu_0\!\int_\Omega G_d(\mathbf{r},\mathbf{r}')\,\mathbf J_i(\mathbf{r}')\,d^dr',
\end{equation}
with $G_2=\tfrac1{2\pi}\ln(1/|\mathbf{r}-\mathbf{r}'|)$ and $G_3=1/(4\pi|\mathbf{r}-\mathbf{r}'|)$. Throughout, we report the dimensionless eigenvalue
\begin{equation}\label{eq:lamtilde}
    \tilde\lambda
    :=\frac{m\,r_0^{\,d-2}\lambda}{\mu_0e^2}
    \overset{\mathrm{a.u.}}{=}
    \frac{r_0^{\,d-2}\lambda}{4\pi\alpha^2} \approx 1494.37 r_0^{\,d-2}\lambda ,
\end{equation}
where $\alpha$ is the fine-structure constant and with $r_0$ the radius of the well. For the disc, $\psi_0$ is normalized over the cross-section, which describes one electron per unit length of the cylinder; $\lambda$ is then a response per unit linear density and has the dimension of a length, while for the ball it is dimensionless, so $\tilde\lambda$ is dimensionless in both. The $\hbar^2$ in the paramagnetic prefactor cancels the $ \hbar^2$ in the energy denominator. Under a uniform scaling of the well, $\lambda$ is invariant for the disc and scales as $1/r_0$ for the ball, so $\tilde\lambda$ depends only on the shape of the well, not on its size, in both geometries.

The second-order energy correction $E^{(2)}[\mathbf A]$ in \eqref{eq:E2} constitutes the leading field-induced shift of the ground-state energy, i.e., the magnetization energy in the linear-response regime. Substituting $\mathbf A=\BS\mathbf B$ and exploiting the symmetry of $\BS$, we can express this energy directly in terms of the magnetic field:

\begin{equation}\label{eq:E2_form}
    E^{(2)}[\mathbf A]=-\tfrac12\langle\mathbf A,\hat{J}\mathbf A\rangle
    =-\tfrac{1}{2\mu_0}\langle\mathbf B,\hat{\Gamma}\mathbf B\rangle,
    \end{equation}

For an eigenfield $\mathbf B_i$, \eqref{eq:E2_form} gives $E^{(2)}[\mathbf A_i]=-\tfrac{1}{2\mu_0} \lambda_i\|\mathbf B_i\|^2$. We therefore refer to eigenmodes with $\lambda_i<0$ as diamagnetic and those with $\lambda_i>0$ as paramagnetic. The term purely diamagnetic refers to a response for which $\hat J_p\mathbf A=\mathbf 0$ in the chosen gauge. The following proposition establishes the nonpositivity of the spectrum for the one-electron ground states considered here.

\begin{proposition}[Nonpositive spectrum]\label{prop:nonpos}
$E^{(2)}[\mathbf A]=-\tfrac12\langle\mathbf A,\hat J\mathbf A\rangle\ge0$ for every $\mathbf A\in L^2(\Omega)^3$, and every eigenvalue of $\hat\Gamma$ satisfies $\lambda_i\le0$.
\end{proposition}

\noindent The proof is given in the Appendix. Equivalently, by \eqref{eq:E2_form}, $\langle\mathbf A,\hat J_p\mathbf A\rangle\le-\langle\mathbf A,\hat J_d\mathbf A\rangle$, which means the paramagnetic response never outweighs the diamagnetic one. The underlying diamagnetic inequality also applies to a spinless one-electron ground state in a real scalar potential, provided the Hamiltonian and energy expansion are well defined. It does not imply nonpositivity for excited states. Nor does the proof extend directly to fermionic many-electron ground states, since taking the modulus of a wavefunction does not preserve antisymmetry.

\begin{proposition}[Bounded response]\label{prop:bounded}
For $d=3$, $\hat\Gamma$ is a bounded self-adjoint operator on $L^2_\sigma(\mathbb R^3)$. For $d=2$, the same holds on axial fields $\mathbf B=B_z\hat{\mathbf z}$, with $\hat\Gamma$ extended by continuity from fields that vanish outside a bounded set.
\end{proposition}

\begin{proposition}[Compact response]\label{prop:compact}
For $d=3$, $\hat\Gamma$ is compact on $L^2_\sigma(\mathbb R^3)$. For $d=2$, the same holds on axial fields.
\end{proposition}

\noindent The proofs are given in the Appendix. For in-plane fields in $d=2$, the operator is not defined on the whole in-plane solenoidal $L^2$ space: the part of $\mathbf B$ outside a disc $D_R\supset\Omega$ then contributes on $D_R$ an axial potential, which is not a two-dimensional gradient and drives a current (\S\ref{sec:admissibility}). Indeed, an in-plane field of arbitrarily small energy can then drive a current of fixed size. Let $A^{(n)}_z=1$ for $r\le r_0$, $1-\ln(r/r_0)/\ln n$ for $r_0<r<nr_0$, and $0$ beyond. Then $\|\mathbf B^{(n)}\|^2=2\pi/\ln n\to0$, while $\hat J\mathbf A^{(n)}=-\tfrac{e^2}{m}\psi_0^2\hat{\mathbf z}$ for every $n$, since $\hat J_p$ has no axial part. This current has net value $-e^2/m$, so $\hat\Gamma\mathbf B^{(n)}$ is not admissible (Proposition~\ref{prop:Linf}) and $\mathbf B^{(n)}\notin\mathcal D(\hat\Gamma)$. On in-plane fields, $\mathcal D(\hat\Gamma)$ is therefore a proper subset of the in-plane solenoidal $L^2$ space. Condition \eqref{eq:inplane_domain} in \S\ref{sec:admissibility} expresses this restriction as zero net axial current. There we solve \eqref{eq:eig_AJ} directly, without invoking the spectral statements above.

\subsection{Gauge invariance of the current response}
\label{sec:gauge_prop}
The following propositions characterize the kernel of the current-response operator $\hat J$. They will be used in the treatment of the harmonic completion of the vector potential and in determining the kernel of $\hat\Gamma$. Here, $\nabla u$ is a vector potential restricted to $\Omega$ and need not belong to the solenoidal magnetic field space $L^2_\sigma(\mathbb R^d)$. Square integrability on $\Omega$ suffices. In the two-dimensional reduction, the scalar $u$ depends only on the in-plane coordinates.

\begin{proposition}[Gradient fields drive no current]\label{prop:gauge}
$\hat{J}(\nabla u)=\mathbf 0$ for every scalar $u$ with $\nabla u\in L^2(\Omega)^3$.
\end{proposition}
\begin{proof}
Since $\nabla\cdot{\mathbf{j}}_{a}\propto\psi_a\psi_0$ and $\psi_0|_{\partial\Omega}=0$, integration by parts gives $\langle{\mathbf{j}}_{a},\nabla u\rangle=-(\kappa_a^2-\kappa_0^2)\langle\psi_a,u\psi_0\rangle$, so $\hat{J}_p\nabla u=-\tfrac{e^2}{m}\sum_{a\neq0}{\mathbf{j}}_{a}\langle\psi_a,u\psi_0\rangle$. Completeness of $\{\psi_a\}_{a\ge0}$ gives $\sum_{a\neq0}\psi_a\langle\psi_a,u\psi_0\rangle=u\psi_0-c_0\psi_0$ with $c_0=\langle\psi_0,u\psi_0\rangle$. Substituting ${\mathbf{j}}_{a}=\psi_a\nabla\psi_0-\psi_0\nabla\psi_a$, the $c_0$ and $u\psi_0\nabla\psi_0$ terms cancel identically and the sum collapses to $-\psi_0^2\nabla u$. Hence $\hat{J}_p\nabla u=+\tfrac{e^2}{m}\psi_0^2\nabla u$, which cancels $\hat{J}_d\nabla u$ exactly.
\end{proof}

\begin{proposition}[Only gradients drive no current]\label{prop:gauge_conv}
If $\mathbf A\in L^2(\Omega)^3$ and $\hat J\mathbf A=\mathbf 0$, then $\mathbf A=\nabla u$ on $\Omega$ for some $u$, so $\nabla\times\mathbf A=\mathbf 0$ there.
\end{proposition}

\noindent The proof is given in the Appendix.

\section{The disc (2D case)}
\label{sec:disc}
\label{sec:disc_setup}

An electron is confined to $D_{r_0}=\{\mathbf{r}\in\mathbb R^2:|\mathbf{r}|\le r_0\}$ with infinite walls. In polar coordinates, the Laplacian separates, and the states are indexed by $n=(\ell,k)$, an angular index $\ell\in\mathbb Z$ and a radial index $k=1,2,\dots$
\begin{equation}\label{eq:psi_disc}
    \psi_n=\rho_n(r)\,e^{i\ell\theta},
    \quad
    \rho_n=N_nJ_{|\ell|}(\kappa_nr),
    \quad
    \kappa_n=\frac{j_{|\ell|,k}}{r_0},
\end{equation}
where $J_{|\ell|}$ is the Bessel function of the first kind and $j_{|\ell|,k}$ its $k$-th positive zero, so that $\psi_n|_{\partial D}=0$, and $N_n$ is fixed by $\int_D|\psi_n|^2d^2r=1$. The ground state, denoted by $n=0$, corresponds to $(\ell,k)=(0,1)$ and is axisymmetric and nodeless,
\begin{equation}\label{eq:ground_disc}
    \psi_0=N_0J_0(\kappa_0r),
    \quad \kappa_0=\frac{j_{0,1}}{r_0},
    \quad \hat L_z\psi_0=0 ,
\end{equation}
carrying zero angular momentum. Writing $\nabla=\hat{\mathbf r}\partial_r+\hat{\boldsymbol\theta} r^{-1}\partial_\theta$, the transition current \eqref{eq:jbn} becomes
\begin{equation}\label{eq:jbn_disc}
    {\mathbf{j}}_{n}=e^{i\ell\theta}
    \Bigl[(\rho_n\rho_0'-\rho_0\rho_n')\hat{\mathbf r}
    -\frac{i\ell}{r}\rho_0\rho_n\hat{\boldsymbol\theta}\Bigr],
\end{equation}
with a radial part carrying the amplitude derivative (the prime denotes $d/dr$), and a tangential part proportional to $\ell$. Crucially, ${\mathbf{j}}_{n}$ is \emph{in-plane}: it has no $\hat{\mathbf z}$ component.

For each $\psi_n$ define the divergence-free fields
\begin{equation}\label{eq:MN_disc}
    \mathbf{M}_n:=\frac1{\kappa_n}\nabla\times(\psi_n\hat{\mathbf z}),
    \qquad
    \mathbf{N}_n:=\frac1{\kappa_n}\nabla\times\mathbf{M}_n=\psi_n\hat{\mathbf z} .
\end{equation}
$\mathbf{M}_n$ is in-plane and $\mathbf{N}_n$ purely axial; both are orthonormal on $D_{r_0}$ and mutually orthogonal, with $\{\mathbf{M}_n\}$ complete on in-plane divergence-free fields tangent to $\partial D_{r_0}$, which include every in-plane current confined to the disc, and $\{\mathbf{N}_n\}$ complete on axial fields.

Because all fields depend on $(x,y)$ only, an axial field generates a purely in-plane curl, whereas an in-plane field generates a purely axial curl. The operator $\BS$ exchanges these sectors exactly as the curl does, while $\hat{J}_d$, multiplication by a scalar, preserves them. It remains to determine the sector of ${\mathbf{j}}_{n}$.

\begin{proposition}[Axial purity]\label{prop:ax_pure}
For an electron confined to any planar region, $\int_\Omega\overline{\mathbf{j}_{n}}\cdot\mathbf{N}_k\,d^2r=0$ for all $n,k$. Hence ${\mathbf{j}}_{n}$ is orthogonal to every axial field. It is in-plane but not divergence-free, so it does not itself lie in the span $\{\mathbf{M}_n\}$.
\end{proposition}
\begin{proof}
Since $\partial_z = 0$, $\nabla\psi_n$ has no $\hat{\mathbf z}$ component, and neither does ${\mathbf{j}}_{n}$. Since $\mathbf{N}_k=\psi_k\hat{\mathbf z}$ is purely axial, the integrand vanishes pointwise.
\end{proof}

\noindent Hence $\hat{J}_p$, whose range is generated by the transition currents ${\mathbf{j}}_{n}$, annihilates every axial field and maps into in-plane fields. With $\hat J_d$, the current of an in-plane potential is in-plane and divergence-free (Proposition~\ref{prop:div_free}), so it lies in the span $\{\mathbf M_n\}$. Tracing $\hat{\Gamma}=\mu_0\BS\hat{J}\BS$ through these rules gives $\hat{\Gamma}=\hat{\Gamma}^{\rm ip}\oplus\hat{\Gamma}^{\rm ax}$, with the superscripts referring to the current orientation:
\begin{itemize}
\item the \textbf{in-plane current family} has in-plane current $\mathbf J_i=\sum_nc_n\mathbf{M}_n$, in-plane $\mathbf A_i$, and axial field $\mathbf B_i=B_{z,i}\hat{\mathbf z}$. Both $\hat{J}_d$ and $\hat{J}_p$ contribute.
\item the \textbf{axial current family} has axial current $\mathbf J_i=\sum_nc_n\mathbf{N}_n$, axial $\mathbf A_i=a\hat{\mathbf z}$, and in-plane field $\mathbf B_i$. Only $\hat{J}_d$ contributes, since ${\mathbf{j}}_{n}$ is in-plane, so ${\mathbf{j}}_{n}\cdot\mathbf A_i=0$.
\end{itemize}

Axial symmetry supplies a second reduction. The response operator decomposes as $\hat{\Gamma}=\bigoplus_{\ell}\hat{\Gamma}_\ell$, where $\hat{\Gamma}_\ell$ acts on fields with angular dependence $e^{i\ell\theta}$. This follows because $|\psi_0|^2$ is axisymmetric and every angular integral reduces to $\int_0^{2\pi}e^{i(\ell_n-\ell_k)\theta}d\theta=2\pi\delta_{\ell_k\ell_n}$. Each $\ell$ sector is therefore an independent eigenproblem, and the $\pm\ell$ sectors are complex conjugates with identical spectra. Hence, every eigenmode with $\ell\neq0$ is accompanied by an eigenmode with the same eigenvalue in the opposite $-\ell$ sector.

\subsection{The in-plane current family}
\label{sec:disc_transverse}

Since $\hat{\Gamma}$ is block-diagonal in $\ell$, an eigencurrent has nonzero coefficients only within a single sector; sums below run over the radial index at that fixed $\ell$.

For $\mathbf J_i=\sum_nc_n\mathbf{M}_n$, extended by zero outside $D$, the potential satisfies $-\nabla^2\mathbf A_i=\mu_0\mathbf J_i$. The particular solution
\begin{equation}\label{eq:split_tr}
    \mathbf A_i^{\rm p}:=\mu_0\sum_n\frac{c_n}{\kappa_n^2}\mathbf{M}_n
\end{equation}
is valid because $-\nabla^2\mathbf{M}_n=\kappa_n^2\mathbf{M}_n$ and the series converges in the Sobolev space $H^2(D_{r_0})$.

It does not, however, generally satisfy the boundary matching required by the full-space potential. The difference is therefore a harmonic completion $\mathbf A_i^{\rm h}$ satisfying $\nabla^2\mathbf A_i^{\rm h}=0$ inside $D_{r_0}$, so that $\mathbf A_i=\mathbf A_i^{\rm p}+\mathbf A_i^{\rm h}$.

The completion is in-plane, divergence-free, harmonic, and regular at the origin. For a field in the angular sector $\ell'$, writing its radial and azimuthal components proportional to $e^{i\ell'\theta}$ gives an equidimensional system whose regular solutions are easily classified. For $\ell'\neq0$, the only regular divergence-free harmonic solution is $\nabla(r^{|\ell'|}e^{i\ell'\theta})$ which carries no curl. For $\ell'=0$, there is one additional regular solution, $\mathbf A^{\rm h}=Br\,\hat{\boldsymbol\theta}$, whose curl is $2B\hat{\mathbf z}$. Hence, for an eigencurrent restricted to the sector $\ell$,
\begin{equation}\label{eq:Ah_general_disc}
    \mathbf A_i^{\rm h}=
    \begin{cases}
      B\,r\,\hat{\boldsymbol\theta}, & \ell=0,\\[2pt]
      \alpha_\ell\,\nabla\bigl(r^{|\ell|}e^{i\ell\theta}\bigr), & \ell\neq0 .
    \end{cases}
\end{equation}

\begin{proposition}[Field of an in-plane eigencurrent]\label{thm:Bz}
For $\mathbf J_i=\sum_nc_n\mathbf{M}_n$ the curl-carrying term of \eqref{eq:Ah_general_disc} is absent, $B=0$, and
\begin{equation}\label{eq:BKM}
    \mathbf B_i=
    \begin{cases}
      \mu_0\sum_n\dfrac{c_n}{\kappa_n}\,\psi_n\,\hat{\mathbf z}, & \mathbf{r}\in D_{r_0},\\[6pt]
      \mathbf 0, & \mathbf{r}\notin D_{r_0} .
    \end{cases}
\end{equation}
\end{proposition}
\begin{proof}
Since $\mathbf{M}_n$ is in-plane, the corresponding magnetic field is axial, $\mathbf B_i=B_z\hat{\mathbf z}$. In the connected exterior of $D_{r_0}$, $\nabla\times\mathbf B_i=\mathbf 0$ implies $\nabla_{xy}B_z=\mathbf 0$. The decay condition therefore gives $B_z^{\rm ext}=0$. Inside the disc,
\[
    B_z^{\rm int}=\mu_0\sum_n(c_n/\kappa_n)\psi_n+2B.
\]
In the absence of a surface current, $B_z$ is continuous across the boundary. Since $\psi_n(r_0)=0$ for every $n$, we obtain $B=0$.
\end{proof}

\noindent With $B=0$, the completion is an explicit gradient, so by Proposition~\ref{prop:gauge} it drives no current at all and drops out of the eigenproblem entirely, i.e.,
\begin{equation}\label{eq:JA_tr}
    \hat{J}\mathbf A_i=\mu_0\sum_{n}\frac{c_n}{\kappa_n^2}\,\hat{J}\mathbf{M}_n.
\end{equation}

Projecting the eigenproblem onto $\mathbf{M}_k$ and using orthonormality turns it into an exact relation between expansion coefficients, and truncating to $N$ basis functions gives the matrix problem
\begin{equation}\label{eq:Teig_tr}
    \mathbf T\mathbf c=\tilde\lambda\,\mathbf c,
    \quad
    \mathbf T=\bigl(-\mathbf D+\bar{\mathbf P}\mathbf W\bar{\mathbf P}^{\dagger}\bigr)
    \boldsymbol\Lambda ,
\end{equation}
with $D_{kn}=\int_D|\psi_0|^2\overline{\mathbf{M}_k}\cdot\mathbf{M}_n\,d^2r$, $\bar P_{kn}=\int_D\overline{\mathbf{M}_k}\cdot{\mathbf{j}}_{n}\,d^2r$, $\Lambda_{nn}=\kappa_n^{-2}$ and $W_{tt}=(\kappa_t^2-\kappa_0^2)^{-1}$ for $t\ne0$ (the transition index excludes the ground state). Since $\boldsymbol\Lambda^{1/2}\mathbf T\boldsymbol\Lambda^{-1/2}=\boldsymbol\Lambda^{1/2}\bigl(-\mathbf D+\bar{\mathbf P}\mathbf W\bar{\mathbf P}^{\dagger}\bigr)\boldsymbol\Lambda^{1/2}$ is Hermitian, the substitution $\mathbf c=\boldsymbol\Lambda^{-1/2}\mathbf d$ symmetrizes $\mathbf T$ without changing its spectrum, so the spectrum is real. Of these matrices, only $\mathbf D$ and $\bar{\mathbf P}$ require quadrature; the diagonal factors are closed form, involving the Bessel zeros directly.

\subsection{The axial current family}
\label{sec:disc_long}

Here $\mathbf J_i=\sum_nc_n\mathbf{N}_n=\sum_nc_n\psi_n\hat{\mathbf z}$ and $\mathbf A_i=a(x,y)\hat{\mathbf z}$, where $a$ is the axial component of the vector potential. Since ${\mathbf{j}}_{n}$ is in-plane, ${\mathbf{j}}_{n}\cdot\mathbf A_i=0$ and $\hat{J}_p\mathbf A_i=\mathbf 0$, which means the family is purely diamagnetic. The field $\mathbf B_i=\nabla a\times\hat{\mathbf z}$ is in-plane and need not vanish outside the disc. The interior and exterior potentials must therefore be matched explicitly.

Inside $D_{r_0}$, one particular solution is $a^{\rm p}=\mu_0\sum_n(c_n/\kappa_n^2)\psi_n$, and again $a^{\rm p}(r_0)=0$ while the true potential has no reason to vanish there. Solving $\nabla^2a^{\rm h}=0$ generally, a harmonic term of angular index $\ell'$ satisfies $h''+r^{-1}h'-\ell'^2r^{-2}h=0$, with solutions $r^{|\ell'|}$, regular at the origin, and $r^{-|\ell'|}$, decaying at infinity. Outside $D_{r_0}$ there is no current, so the same two solutions are available there. For an eigencurrent confined to the sector $\ell\neq0$, regularity inside and decay outside select the harmonic completion $a^{\rm h}=b_\ell r^{|\ell|}e^{i\ell\theta}$ inside $D_{r_0}$ and the decaying exterior solution $a=\delta_\ell r^{-|\ell|}e^{i\ell\theta}$. Continuity of $a$ and $\partial_ra$ at $r_0$ then gives $\delta_\ell=b_\ell r_0^{2|\ell|}$ and fixes the coefficient
\begin{equation}\label{eq:gamma_disc}
    b_\ell=\sum_nc_n\gamma_n,
    \quad
    \gamma_n=\frac{\mu_0N_nJ_{|\ell|+1}(j_{|\ell|,k})}{2|\ell|\kappa_nr_0^{|\ell|-1}} .
\end{equation}
The exterior field $\mathbf B_i$ therefore decays as $r^{-|\ell|-1}$. Unlike the in-plane current family, this completion is not a gradient in the reduced space and contributes to the current response. Projecting \eqref{eq:eig_AJ} onto $\mathbf N_k$ gives
\[
    \lambda_i c_k=-\frac{e^2}{m}\langle\psi_k,w a\rangle,
    \qquad w=|\psi_0|^2 .
\]
The matrix $\mathbf K$ represents the potential construction divided by $\mu_0$, combining the particular solution and its rank-one harmonic completion, whereas $\tilde{\mathbf D}$ represents multiplication by $w$. In the dimensionless eigenproblem $\mathbf T\mathbf c=\tilde\lambda\mathbf c$, the matrices are written as
\begin{equation}\label{eq:Teig_long}
    \mathbf T=-\tilde{\mathbf D}\,\mathbf K,
    \quad
    \mathbf K=\boldsymbol\Lambda+\mathbf U,
\end{equation}
with $\tilde D_{kn}=\int_Dw\,\overline{\psi_k}\psi_n\,d^2r$, and $U_{kn}=\gamma_n\mu_k/\mu_0$ with $\mu_k:=\langle\psi_k,r^{|\ell|}e^{i\ell\theta}\rangle$. Since $\gamma_k/\mu_k$ is independent of the radial index, the sector block $\mathbf U^{(\ell)}$ is symmetric and rank one, so the sector eigenproblem reduces to a secular equation for a rank-one update.

The in-plane current family ($\hat\Gamma^{\rm ip}$) is thus \emph{dark}, with vanishing exterior magnetic fields (Proposition~\ref{thm:Bz}), while the axial current family ($\hat\Gamma^{\rm ax}$) is \emph{bright}, being capable of generating exterior fields.

\subsection{The exceptional axial-current \texorpdfstring{$\ell=0$}{l=0} sector}
\label{sec:admissibility}

The axisymmetric axial-current sector requires separate consideration because the radial harmonic solutions differ from those for $\ell\neq0$. For $\ell=0$, the radial harmonic equation $h''+r^{-1}h'=0$ has the independent solutions $1$ and $\ln r$. Regularity leaves only a constant completion $b_0$ inside, while outside $a=\alpha_0+\beta_0\ln r$. Continuity of $\partial_ra$ fixes
\begin{equation}\label{eq:beta0_disc}
    \beta_0=-\frac{\mu_0Q}{2\pi},
    \qquad Q:=\int_DJ_z\,d^2r ,
\end{equation}
the net current through the disc, which is nonzero only in this axisymmetric sector.

\paragraph{Infinite energy.} A mode with $Q\neq0$ is the field of an infinite straight current. It is a legitimate magnetostatic solution, but it carries infinite magnetic energy.

\begin{proposition}[Infinite energy of a net current]\label{prop:Linf}
If $Q\neq0$ then $\|\mathbf B\|_{L^2(\mathbb R^2)}=\infty$.
\end{proposition}
\begin{proof}
On a circle $C_r$ of radius $r>r_0$, Amp\`ere's law gives $\oint_{C_r}\mathbf B\cdot d\boldsymbol\ell=\mu_0Q$, so by Cauchy--Schwarz $\mu_0^2|Q|^2\le 2\pi r\int_0^{2\pi}|B_\theta|^2\,r\,d\theta$, whence $\int_0^{2\pi}|\mathbf B|^2r\,d\theta\ge\mu_0^2|Q|^2/(2\pi r)$, and $\|\mathbf B\|^2_{L^2}\ge\int_{r_0}^\infty\mu_0^2|Q|^2/(2\pi r)\,dr=\infty$.
\end{proof}

\noindent Such a field is therefore not admissible: it lies outside $L^2_\sigma(\mathbb R^2)$, and the chain \eqref{eq:chain} does not apply to it. Every $\ell\neq0$ mode, by contrast, has $|\mathbf B_i|=O(r^{-|\ell|-1})$, which is square integrable, and is unaffected.

\paragraph{An indeterminate completion.} For $Q\neq 0$, neither the matching conditions at $r_0$ nor the logarithmic asymptotic behaviour determine the additive constant of $a(r)$. The transformation $a(r)\mapsto a(r)+C$ leaves the magnetic field unchanged but alters the current response by $-(e^2/m)wC\hat{\mathbf z}$. In three dimensions, the corresponding change of the vector potential, $C\hat{\mathbf z}=\nabla(Cz)$, is a gauge transformation. The associated transformation of the electronic wavefunction, however, is incompatible with the restriction to $z$-independent states. The ambiguity is thus a consequence of the dimensional reduction.

\paragraph{Finite-energy in-plane response.} For in-plane fields, finite energy of the induced magnetic field requires vanishing net axial current $Q=0$ (Proposition~\ref{prop:Linf}). Since $\hat J_p$ has no axial contribution, this condition can be expressed using \eqref{eq:Jd_op} as
\begin{equation}\label{eq:inplane_domain}
    \int_D|\psi_0|^2A_z\,d^2r=0.
\end{equation}
This restricts the domain $\mathcal D(\hat\Gamma)$.

Even with the condition that $\mathbf A$ decays at infinity, magnetic fields differing only outside the disc can induce different currents inside it. For example, adding $Cg\hat{\mathbf z}$ to $\mathbf A$, where $g=1$ on $D$ and decays outside, changes the induced current by $-(e^2/m)|\psi_0|^2C\hat{\mathbf z}$. Condition \eqref{eq:inplane_domain} excludes such changes from $\mathcal D(\hat\Gamma)$ for $C\neq0$.

For $\ell=0$, the condition $Q=0$ implies that $\mathbf B_i=\mathbf 0$ outside $D_{r_0}$. Together with the decay condition on $\mathbf A_i$, this yields the boundary conditions $a(r_0)=\partial_ra(r_0)=0$. The radial eigenvalue equation \eqref{eq:eig_AJ} then admits only the trivial solution for $\lambda_i\neq0$. Hence there are no nonzero response eigenvalues in the axial-current $\ell=0$ sector.

\subsection{The kernel of \texorpdfstring{$\hat\Gamma$}{Gamma}}
\label{sec:disc_kernel}

Let $\mathbf B\in\mathcal D(\hat\Gamma)$ vanish inside $D_{r_0}$. Its potential satisfies $\nabla\times\mathbf A=\mathbf 0$ and $\nabla\cdot\mathbf A=0$ there. For axial fields we may use $\BS(\mathbf 1_{D_R}\mathbf B)$ with $D_R\supset D_{r_0}$, as in the proof of Proposition~\ref{prop:bounded}. The general form of the potential inside the disc is
\begin{equation}\label{eq:kernel_A_split}
    \mathbf A|_{D_{r_0}}=\nabla_{xy}\phi+C\hat{\mathbf z},
    \qquad \nabla_{xy}^2\phi=0 ,
\end{equation}
with $C$ constant. For axial fields $C=0$ automatically; for in-plane fields, \eqref{eq:inplane_domain} gives $C\int_D|\psi_0|^2\,d^2r=C=0$. Thus $\mathbf A$ is a gradient inside the disc, and Proposition~\ref{prop:gauge} gives $\hat J\mathbf A=\mathbf 0$, hence $\hat\Gamma\mathbf B=\mathbf 0$. Conversely, if $\hat\Gamma\mathbf B=\mathbf 0$, Amp\`ere's law gives $\hat J\mathbf A=\mathbf 0$. Proposition~\ref{prop:gauge_conv} then implies $\mathbf A=\nabla u$ inside $D_{r_0}$ and hence $\mathbf B=\mathbf 0$ there. Thus,
\begin{equation}\label{eq:kernel_disc}
    \ker\hat\Gamma=
    \{\mathbf B\in\mathcal D(\hat\Gamma):
      \mathbf B|_{D_{r_0}}=\mathbf 0\}.
\end{equation}

By symmetry of $\hat\Gamma$, eigenfields with nonzero eigenvalues are orthogonal to its kernel, including eigenfields of the axial current family with nonvanishing exterior fields. For axial fields, compactness and self-adjointness (Propositions~\ref{prop:bounded} and~\ref{prop:compact}) imply that the nonzero eigenvalues are isolated, have finite multiplicity, and can accumulate only at zero. Their eigenfields are complete in the axial subspace orthogonal to the kernel.

\subsection{Response to a uniform field}
\label{sec:disc_induced}

Although a uniform applied field $\mathbf B_{\rm ext}=B_0\hat{\mathbf z}$ does not belong to $L^2_\sigma(\mathbb R^2)$, its response can be obtained directly from $\hat J$. The corresponding symmetric-gauge vector potential $\mathbf A=\tfrac{B_0}{2}r\hat{\boldsymbol\theta}$ is purely azimuthal and axisymmetric, and thus induces only an in-plane current.

Since $\hat H^{(1)}\propto\hat L_z$ and the ground state satisfies $\hat L_z\psi_0=0$ by \eqref{eq:ground_disc}, the paramagnetic response vanishes identically. The induced current is therefore purely diamagnetic,
\begin{equation}\label{eq:J_disc}
    \mathbf J=-\frac{e^2B_0}{2m}
    |\psi_0(r)|^2\,r\,\hat{\boldsymbol\theta},
\end{equation}
and integrating $-\partial_r B_z=\mu_0 J_\theta$ with $B_z(r_0^-)=0$ yields
\begin{equation}\label{eq:Bz_ind_disc}
    B_z^{\rm ind}(r)=-\frac{\mu_0e^2B_0}{2m}
    \int_r^{r_0}|\psi_0(r')|^2r'\,dr'.
\end{equation}
The induced magnetic field opposes the applied field throughout the interior and vanishes identically outside the disc, in agreement with Proposition~\ref{thm:Bz}.

\section{The ball (3D case)}
\label{sec:ball}

We now consider the corresponding three-dimensional problem of an electron confined to a spherical well. The spherical symmetry allows a decomposition into toroidal and poloidal families of eigencurrents. As in the disc, one family produces magnetic fields confined to the well, whereas the other can generate exterior multipole fields. The comparison of the two geometries allows us to distinguish their common spectral properties from those specific to the two-dimensional reduction.

\subsection{Separation of variables and vector-field basis}
\label{sec:ball_setup}

An electron is confined to $S_{r_0}=\{|\mathbf{r}|\le r_0\}$. Separating variables, with $n=(\ell,m,s)$,
\begin{equation}\label{eq:psi_ball}
    \psi_n=N_{\ell s}\,j_\ell(\kappa_nr)\,Y_\ell^m(\theta,\varphi),
    \qquad
    \kappa_n=\frac{X_{\ell s}}{r_0},
\end{equation}
where $Y_\ell^m$ are the standard complex orthonormal spherical harmonics (Condon--Shortley convention), $j_\ell$ is the spherical Bessel function of the first kind, and $X_{\ell s}$ is its $s$-th positive zero. The normalization constant $N_{\ell s}$ is chosen positive and determined by
\begin{equation}
    N_{\ell s}^{-2}
    = \int_0^{r_0} j_\ell^2(\kappa_n r)\,r^2\,dr
    = \frac{r_0^3}{2}\,j_{\ell+1}^2(X_{\ell s}).
\end{equation}
We define $\rho_n(r):=N_{\ell s}j_\ell(\kappa_n r)$. The ground state, denoted by $n=0$, corresponds to $(\ell,m,s)=(0,0,1)$ and is nodeless and spherically symmetric,
\begin{equation}\label{eq:psi0_ball}
    \psi_0=\rho_0(r)Y_0^0,\quad
    \rho_0=\sqrt{\tfrac2{r_0}}\,\frac{\sin(\pi r/r_0)}{r},
    \quad \hat L_z\psi_0=0,
\end{equation}
so $w(r):=|\psi_0|^2$ depends on $r$ alone.

Since $\nabla\psi_0$ is purely radial, the transition-current field $\mathbf j_n$ defined in \eqref{eq:jbn} takes the form
\begin{equation}\label{eq:jbn_ball}
    {\mathbf{j}}_{n}=Y_0^0\bigl[\rho_n\rho_0'-\rho_0\rho_n'\bigr]Y_\ell^m\,\hat{\mathbf r}
    -Y_0^0\,\frac{\rho_0\rho_n}{r}\,\nabla_\omega Y_\ell^m .
\end{equation}
where
\begin{equation}
    \nabla_\omega :=
    \hat{\boldsymbol\theta}\frac{\partial}{\partial\theta}
    + \frac{\hat{\boldsymbol\varphi}}{\sin\theta}
    \frac{\partial}{\partial\varphi}
\end{equation}
denotes the angular gradient on the unit sphere.

A divergence-free vector basis is built from the position vector $\mathbf{r}$. The states $\psi_n$ with $n=(0,0,s)$ do not contribute to the basis, since $\nabla\times(\mathbf r\,\psi_n) =\mathbf 0$ in these cases. The basis is therefore defined only for $\ell\geq 1$:
\begin{equation}\label{eq:MN_ball}
   \mathbf{T}_n:=\frac{\nabla\times(\mathbf{r}\psi_n)}{\sqrt{\ell(\ell+1)}}=-\rho_n\boldsymbol{\Phi}_{\ell m},
    \qquad
    \mathbf{P}_n:=\frac{\nabla\times\mathbf{T}_n}{\kappa_n},
\end{equation}

toroidal and poloidal, respectively, with the toroidal vector spherical harmonic $\boldsymbol{\Phi}_{\ell m}:={\hat{\mathbf r}\times\nabla_\omega Y_\ell^m}/{\sqrt{\ell(\ell+1)}}$. The curl relates them symmetrically, $\nabla\times\mathbf{T}_n=\kappa_n\mathbf{P}_n$ and $\nabla\times\mathbf{P}_n=\kappa_n\mathbf{T}_n$, so $\BS$ interchanges the families.

Placing ${\mathbf{j}}_{n}$ in one family, not both, plays the same role as Proposition~\ref{prop:ax_pure} did for the disc, but for a different reason. There, ${\mathbf{j}}_{n}$ was purely in-plane simply because every state depends only on $(x,y)$, with no computation needed. Here, the analogous purity is not automatic. It holds only because the ground state $\psi_0$ is spherically symmetric, and the next proposition uses that fact directly.

\begin{proposition}[Absence of toroidal transition-current components]\label{prop:tor_pure}
$\langle{\mathbf{j}}_{n},\mathbf{T}_k\rangle=\int_{S_{r_0}}\overline{\mathbf{j}_n}\cdot\mathbf{T}_k\,d^3r=0$ for all $n,k$. Hence ${\mathbf{j}}_{n}$ is orthogonal to every toroidal field. It is not divergence-free, so it does not itself lie in the poloidal span.
\end{proposition}
\begin{proof}
By \eqref{eq:jbn_ball}, ${\mathbf{j}}_{n}$ has radial part $\propto Y_\ell^m\hat{\mathbf r}$ and tangential part $\propto\nabla_\omega Y_\ell^m$; $\mathbf{T}_k$ has no radial part, and tangential part $\propto\hat{\mathbf r}\times\nabla_\omega Y_{\ell'}^{m'}$. For any $f,g$ of angle alone, $\nabla_\omega f\cdot(\hat{\mathbf r}\times\nabla_\omega g)$ is the angular divergence of $f\,(\hat{\mathbf r}\times\nabla_\omega g)$, which integrates to zero over the full angular range at each $r$. Integrating this over $r\in[0,r_0]$ gives $\int_{S_{r_0}}\overline{\mathbf{j}_n}\cdot\mathbf{T}_k\,d^3r=0$.
\end{proof}

\noindent The consequences mirror the disc exactly: $\hat{J}_p$ annihilates every toroidal field and maps into fields with no toroidal part, so that the current of a poloidal potential, divergence-free by Proposition~\ref{prop:div_free}, lies in the poloidal span, $\hat{J}_d$ preserves both, and $\BS$ interchanges them, so $\hat{\Gamma}=\hat{\Gamma}^{\rm tor}\oplus\hat{\Gamma}^{\rm pol}$, with the superscripts referring to the current families:
\begin{itemize}
\item the \textbf{poloidal current family}: poloidal current, poloidal $\mathbf A_i$, toroidal field; both $\hat{J}_d$ and $\hat{J}_p$ contribute;
\item the \textbf{toroidal current family}: toroidal current, toroidal $\mathbf A_i$, poloidal field; only $\hat{J}_d$ contributes.
\end{itemize}
Full rotational symmetry supplies a stronger second reduction than the disc's single angular index: every matrix element carries $\delta_{\ell_k\ell_n}\delta_{m_km_n}$, and the block matrix does not depend on $m$, so each eigenvalue of the block-$\ell$ matrix appears with multiplicity at least $2\ell+1$. It therefore suffices to solve each angular sector for $m=0$. The response operator decomposes as $\hat{\Gamma}=\bigoplus_{\ell,m}\hat{\Gamma}_{\ell m}$, with each block $\hat{\Gamma}_{\ell m}$ acting on fields of angular type $(\ell,m)$.

\subsection{Toroidal and poloidal families}
\label{sec:ball_families}

The potential of an eigencurrent splits as before, $\mathbf A_i=\mathbf A_i^{\rm p}+\mathbf A_i^{\rm h}$ with $\mathbf A_i^{\rm p}=\mu_0\sum_n(c_n/\kappa_n^2)\mathbf X_n$, where $\mathbf X_n=\mathbf P_n$ for the poloidal and $\mathbf X_n=\mathbf T_n$ for the toroidal family. The particular solution does not in general satisfy the matching conditions at $r=r_0$.

\begin{proposition}[Regular divergence-free harmonic fields]\label{prop:hom_general}
Let $\nabla^2\mathbf A=\mathbf 0$ and $\nabla\cdot\mathbf A=0$. Then, regular on $S_{r_0}$,
\begin{equation}\label{eq:hom_int}
    \mathbf A=\underbrace{\nabla\chi}_{\rm lamellar}
    +\underbrace{\sum_{\ell\ge1,m}\gamma_{\ell m}r^\ell\boldsymbol{\Phi}_{\ell m}}_{\rm toroidal},
    \quad \chi=\sum_{\ell\ge1,m}\delta_{\ell m}r^\ell Y_\ell^m ,
\end{equation}
a possible $\ell=0$ constant in $\chi$ having been dropped, since its gradient vanishes. On $r>r_0$ with $\mathbf A\to\mathbf 0$ and zero flux through a surrounding sphere, the same holds with the solid harmonics $r^\ell Y_\ell^m$ and $r^\ell\boldsymbol{\Phi}_{\ell m}$ replaced by $r^{-(\ell+1)}Y_\ell^m$ and $r^{-(\ell+1)}\boldsymbol{\Phi}_{\ell m}$. No other regular divergence-free harmonic families occur.
\end{proposition}

\noindent The proof is given in the Appendix. The classification applies to both families.

For the \textbf{poloidal} family, the potential is poloidal, so its completion has $\gamma_{\ell m}=0$. It is $\nabla\chi$, a pure gradient, and induces no current by Proposition~\ref{prop:gauge}. The family needs no correction. The dimensionless eigenvalue problem takes the form of \eqref{eq:Teig_tr} with $\mathbf D_{kn}$ and $\bar{\mathbf P}_{kn}$ now the corresponding radial integrals over the poloidal basis and an overall factor of $r_0$ in $\mathbf T$, as required by \eqref{eq:lamtilde}.

The magnetic field generated by a poloidal current is toroidal throughout space. In the current-free exterior it is also curl-free, so it can be written as $\mathbf B_i=-\nabla\Phi_M$. Since $\hat{\mathbf r}\cdot\mathbf B_i=0$, $\partial_r\Phi_M=0$, and harmonicity gives $\nabla_\omega^2\Phi_M=0$. Thus $\Phi_M$ is constant and the exterior field vanishes identically.

For the \textbf{toroidal} family, $\mathbf J_i=\sum_sc_s\mathbf T_s$, and the completion is the toroidal term of \eqref{eq:hom_int}, whose coefficient $\gamma_{\ell m}$ is determined by boundary matching at $r=r_0$:
\begin{equation}\label{eq:gamma_moment}
   \gamma_{\ell m}=-\mu_0\sum_s\alpha_sc_s ,
    \quad
    \alpha_s=\frac{h_s}{(2\ell+1)r_0^{2\ell+1}} ,
\end{equation}
with $h_s=\int_0^{r_0}r^{\ell+2}\rho_s\,dr$. Unlike the disc's axial current family, no basis field is extended past $r_0$, and no series is summed to get here: Proposition~\ref{prop:hom_general} already fixes $\gamma_{\ell m}$ to one number. Equation~\eqref{eq:gamma_moment} just rewrites that number in terms of the eigencurrent's own coefficients $c_s$. Both $\mathbf A_i$ and its completion are toroidal, so Proposition~\ref{prop:tor_pure} gives $\hat{J}_p\mathbf A_i=\mathbf 0$, and the family is purely diamagnetic. As for the disc's axial current family, the completion enters as a rank-one correction to the diamagnetic matrix,
\begin{equation}\label{eq:Teig_tor}
    \tilde{\mathbf T}=-r_0\bigl[\tilde{\mathbf D}\boldsymbol\Lambda
    +\mathbf q\,\boldsymbol\alpha^{\dagger}\bigr],
\end{equation}
with $\boldsymbol\alpha$ the vector of \eqref{eq:gamma_moment}, $\mathbf q$ the vector $q_k:=\int_0^{r_0}\!w\rho_kr^{\ell+2}dr$, and $\tilde D_{kn}=\int_0^{r_0}w\rho_k\rho_n r^2\,dr$ and $\Lambda_{nn}=\kappa_n^{-2}$. The factor $r_0$ converts the matrix to the dimensionless eigenvalue convention \eqref{eq:lamtilde}. This rank-one term shifts the spectrum appreciably. Outside, the potential carries only its completion, and one curl gives
\begin{equation}\label{eq:B_decay}
    |\mathbf B_i(\mathbf{r})|=O\bigl(r^{-(\ell+2)}\bigr),\qquad r\to\infty .
\end{equation}
Since the eigencurrent occupies a single $(\ell,m)$ block, its exterior field, if nonzero, has the form of a $2^\ell$-pole, with strength set entirely by $\sum_sc_sh_s$. The poloidal current family ($\hat\Gamma^{\rm pol}$) is thus \emph{dark}, while the toroidal current family ($\hat\Gamma^{\rm tor}$) is \emph{bright}.

\subsection{The kernel of \texorpdfstring{$\hat\Gamma$}{Gamma}}
\label{sec:ball_kernel}

The kernel argument is similar to the disc's, with one step removed. Let $\mathbf B$ vanish inside the ball; its potential $\mathbf A=\BS\mathbf B$ is curl-free and divergence-free throughout $S_{r_0}$. In three dimensions this forces $\mathbf A|_{S_{r_0}}=\nabla\chi$ immediately, with no axial-constant alternative to exclude, so Proposition~\ref{prop:gauge} applies directly. The converse follows exactly as for the disc, from Proposition~\ref{prop:gauge_conv}, and
\begin{equation}\label{eq:kernel_ball}
    \ker\hat{\Gamma}=\{\mathbf B:\ \nabla\cdot\mathbf B=0,\ \mathbf B|_{S_{r_0}}=\mathbf 0\} .
\end{equation}

In contrast to the disc, the response operator for the ball is defined on all of $L^2_\sigma(\mathbb R^3)$. The discreteness of the nonzero spectrum and the completeness of the corresponding eigenfields on $(\ker\hat\Gamma)^\perp$ follow from Propositions~\ref{prop:bounded} and~\ref{prop:compact}.

\subsection{Response to a uniform field}
\label{sec:ball_induced}

For $\mathbf B_{\rm ext}=B_0\hat{\mathbf z}$ the symmetric-gauge potential is
\begin{equation}\label{eq:A_applied_ball}
    \mathbf A=\tfrac12\mathbf B_{\rm ext}\times\mathbf{r}
    =-\frac{B_0}2\sqrt{\frac{8\pi}3}\;r\,\boldsymbol{\Phi}_{10},
\end{equation}
exactly the toroidal solid harmonic $r^\ell\boldsymbol{\Phi}_{\ell m}$ at $\ell=1$, $m=0$, which is the completion profile of the toroidal family. The induced current therefore lives entirely in the toroidal $(1,0)$ block, and by Proposition~\ref{prop:tor_pure} the paramagnetic response vanishes term by term, for the same physical reason as in the disc: the perturbation couples through $\hat L_z$, and $\hat L_z\psi_0=0$.

Since the whole current is one radial profile times $\boldsymbol{\Phi}_{10}$, we can perform the basis sum in closed form. Writing $\mathbf A_{\rm ind}=a(r)\sin\theta\,\hat{\boldsymbol\varphi}$, the equation reduces to the $\ell=1$ radial problem, whose homogeneous solutions $r$ and $r^{-2}$ are exactly the interior and exterior completion profiles, and the Green function built from them gives
\begin{equation}\label{eq:a_closed}
    a(r)=\frac{\mu_0}3\Bigl[\frac1{r^2}\int_0^rs^3g\,ds+r\int_r^{r_0}g\,ds\Bigr],
    \ \ g:=-\frac{e^2B_0}{2m}wr .
\end{equation}
Outside, where $g$ vanishes, the profile $a(r)$ reduces to a pure dipole. Here the contrast with the disc is at its sharpest: the same uniform applied field produces a response confined entirely to the well in two dimensions, and one producing an exterior dipole field in three. At the center the induced field is uniform and axial, $\mathbf B_{\rm ind}(\mathbf 0)=-\sigma B_0\hat{\mathbf z}$ with $\sigma=\tfrac{\mu_0e^2}{12\pi m}\langle 1/r\rangle$, where $\langle1/r\rangle:=\int|\psi_0|^2r^{-1}d^3r$, opposing the applied field.

\begin{figure}[tb]
\centering
\begin{subfigure}{\linewidth}
\centering
\figimg{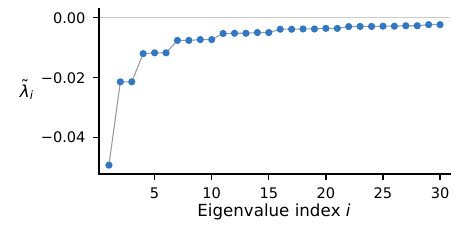}{0.97\linewidth}
\caption{}
\label{fig:disc_spectrum_transverse}
\end{subfigure}
\begin{subfigure}{\linewidth}
\centering
\figimg{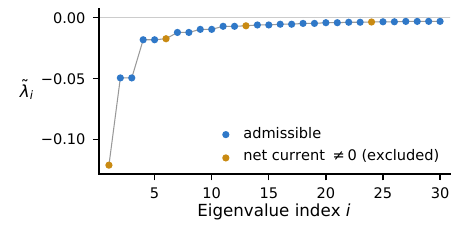}{0.97\linewidth}
\caption{}
\label{fig:disc_spectrum_longitudinal}
\end{subfigure}
\caption{Eigenvalue spectra of $\hat{\Gamma}$ for the disc, in the dimensionless form \eqref{eq:lamtilde}: (a) in-plane and (b) axial current families. Nonzero eigenvalues from the unconstrained $\ell=0$ axial-current calculation are plotted in yellow ochre and are not part of the admissible spectrum; admissible modes are shown in blue.}
\label{fig:disc_spectrum}
\end{figure}

\begin{figure}[tb]
\centering
\begin{subfigure}{\linewidth}
\centering
\figimg{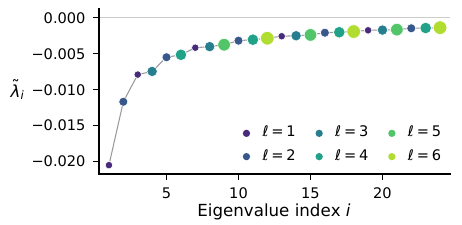}{0.97\linewidth}
\caption{}
\label{fig:ball_spectrum_poloidal}
\end{subfigure}
\begin{subfigure}{\linewidth}
\centering
\figimg{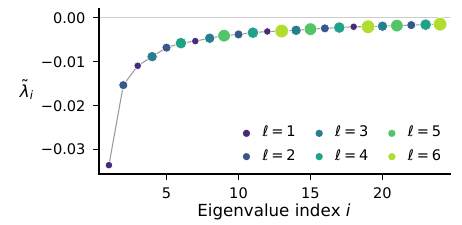}{0.97\linewidth}
\caption{}
\label{fig:ball_spectrum_toroidal}
\end{subfigure}
\caption{Eigenvalue spectra of $\hat{\Gamma}$ for the ball: (a) poloidal and (b) toroidal current families. Point area increases with the angular multiplicity $2\ell+1$ and color encodes $\ell$; every mode is admissible.}
\label{fig:ball_spectrum}
\end{figure}

\section{Numerical results}
\label{sec:numerics}

\paragraph{Method.} For the disc we use angular truncation $\ell=0,\dots,10$, with $\cos\ell\theta$ and $\sin\ell\theta$ for each $\ell\ge1$, and radial truncation $k=1,\dots,10$ per sector, giving $N=210$ basis functions, with radial integrals on a $4000$-node grid and the double integral of the axial-current kernel on an $800$-node grid. For the ball we use $\ell=1,\dots,6$ with $12$ overtones per $\ell$, and the matrix elements are evaluated by adaptive quadrature. All spectra are reported in the dimensionless form \eqref{eq:lamtilde}, which depends only on the shape of the well. The basis is analytic, and the spectra come from diagonalizing the truncated matrices; since the sectors decouple, the angular truncation does not affect them, and a larger radial truncation or finer quadrature leaves the plotted eigenvalues unchanged at the scale of the figures.

For the disc, the axial-current eigenvalues come from the Green-function form of the kernel, using the same program code at every $\ell$ with only the kernel swapped. For $\ell\neq0$, this is checked against the cheaper closed form \eqref{eq:gamma_disc}. No admissibility constraint is imposed in the computation. The resulting nonzero eigenvalues in the $\ell=0$ axial-current sector are shown separately in ochre in Figure~\ref{fig:disc_spectrum}, since the admissible operator has no nonzero eigenvalue in this sector (\S\ref{sec:admissibility}). For the ball, the toroidal completion \eqref{eq:gamma_moment} is closed-form throughout, so \eqref{eq:Teig_tr}--\eqref{eq:Teig_tor} is used directly.

The particular-plus-completion form is kept in the derivation above because it is what makes the distinction in exterior fields and the $\ell=0$ indeterminacy visible. The Green route, used for computation, generalizes to geometries with no closed form.

\paragraph{Spectra.} Figure~\ref{fig:disc_spectrum} shows the disc's in-plane and axial current spectra, with the computed $\ell=0$ axial-current eigenvectors, which lie outside $\mathcal D(\hat\Gamma)$, marked separately (\S\ref{sec:admissibility}). Figure~\ref{fig:ball_spectrum} shows the ball's poloidal and toroidal spectra, with point area encoding the multiplicity $2\ell+1$; no mode here is inadmissible. In both, all computed nonzero response eigenvalues are negative, in agreement with Proposition~\ref{prop:nonpos}, and the spectra approach zero.

The eigenvalues quantify the magnetic response strength of the individual eigenfields. For fields of equal norm within a given geometry, the magnitude of the second-order energy correction is proportional to $|\lambda_i|$, according to \eqref{eq:E2_form}. In the disc, the leading in-plane current mode is nondegenerate ($\ell=0$) and the leading admissible axial-current mode is twofold degenerate ($\ell=1$), both with $\tilde\lambda\approx-0.0493$. In the ball, the leading poloidal and toroidal eigenvalues are approximately $-0.0205$ and $-0.0336$, respectively, both in the $\ell=1$ sector with threefold angular multiplicity. In fact, the disc's in-plane $\ell=0$ and axial $|\ell|=1$ radial sectors are isospectral, since both are purely diamagnetic and reduce to $f''+f'/r-f/r^2=\tfrac{\mu_0e^2}{m\lambda}wf$ for the profile $f$ of $A_\theta$ or $a$, with $f\propto r$ at the origin and $f\propto1/r$ outside the disc. By contrast, the leading toroidal current mode of the ball has a larger response strength than the leading poloidal current mode.

The angular multiplicities follow from the irreducible representations of $D_{\infty h}$ for the disc and $K_h$ for the ball. The leading in-plane and axial current modes of the disc have symmetry types $\Sigma_g^-$ and $\Pi_g$, respectively; the leading poloidal and toroidal current modes of the ball have symmetry types $P_u$ and $P_g$, respectively. The symmetry classification is given in the \hyperref[app:symmetry]{Appendix}.

\begin{figure}[tb]
\centering
\begin{subfigure}{\linewidth}
\centering
\figimg{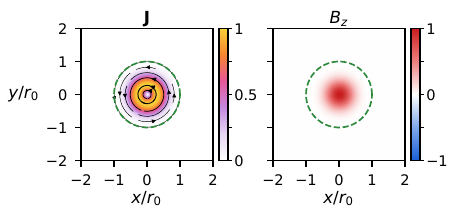}{0.97\linewidth}
\caption{}
\label{fig:disc_trans1}
\end{subfigure}
\begin{subfigure}{\linewidth}
\centering
\figimg{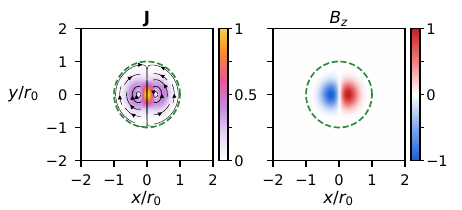}{0.97\linewidth}
\caption{}
\label{fig:disc_trans2}
\end{subfigure}
\caption{Disc, in-plane eigencurrents and their induced fields: (a) leading mode, $\ell=0$, $\tilde\lambda=-0.0493$; (b) second mode, $\ell=1$, $\tilde\lambda=-0.0214$. Each panel is scaled to its own maximum.}
\label{fig:disc_trans}
\end{figure}

\begin{figure}[tb]
\centering
\begin{subfigure}{\linewidth}
\centering
\figimg{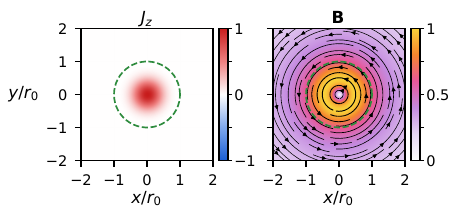}{0.97\linewidth}
\caption{}
\label{fig:disc_long1}
\end{subfigure}
\begin{subfigure}{\linewidth}
\centering
\figimg{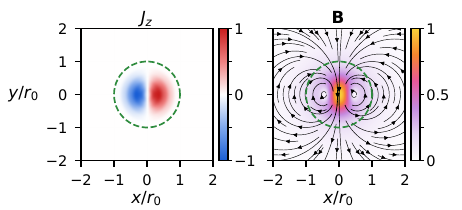}{0.97\linewidth}
\caption{}
\label{fig:disc_long2}
\end{subfigure}
\caption{Disc, axial eigencurrents and their induced fields: (a) leading eigenvector of the unconstrained calculation in the excluded $\ell=0$ sector (\S\ref{sec:admissibility}), $\tilde\lambda=-0.121$; (b) second mode, admissible, $\ell=1$, $\tilde\lambda=-0.0493$. Each panel is scaled to its own maximum.}
\label{fig:disc_long}
\end{figure}

\begin{figure}[tb]
\centering
\begin{subfigure}{\linewidth}
\centering
\figimg{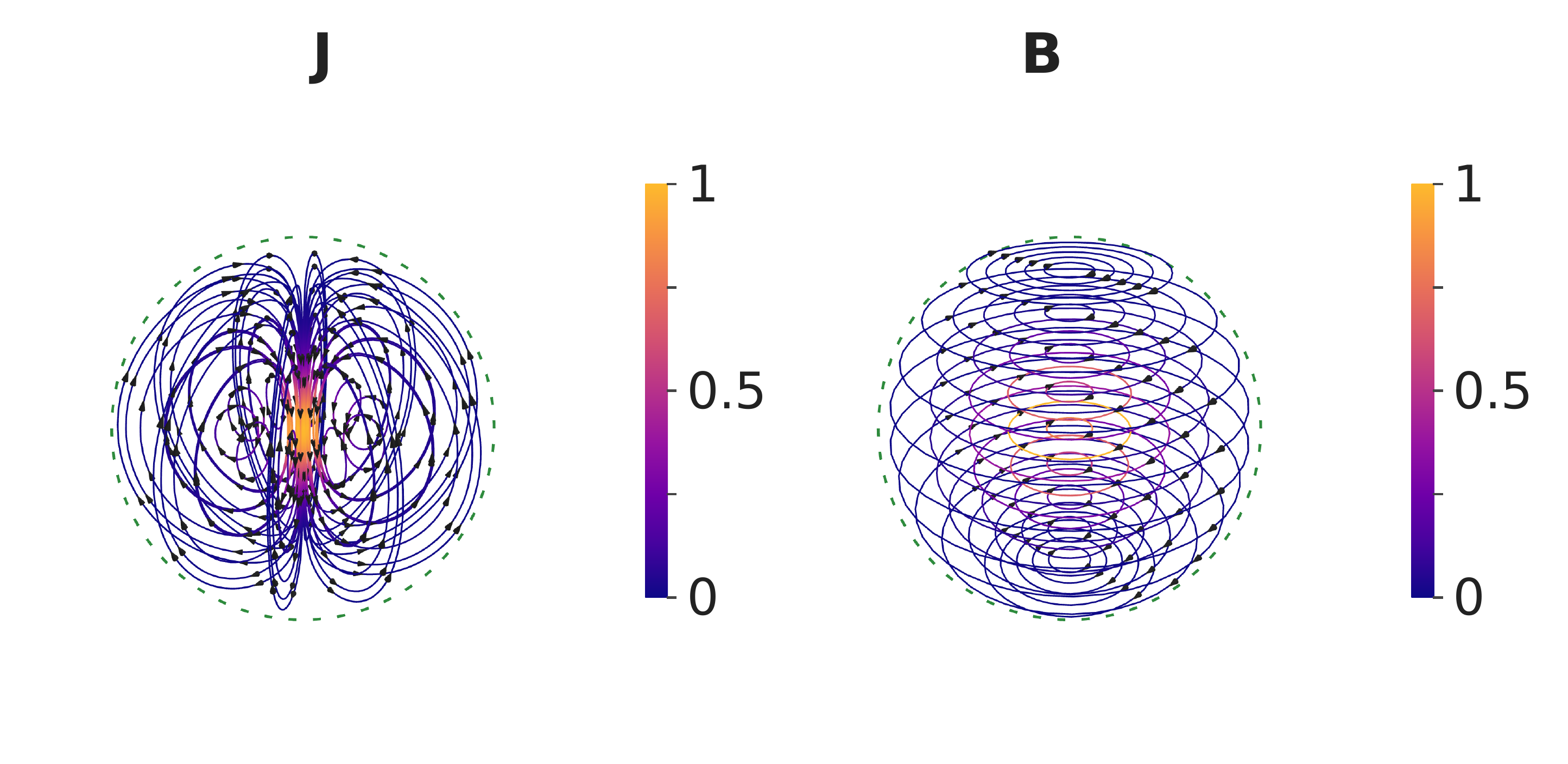}{0.97\linewidth}
\caption{}
\label{fig:ball_pol}
\end{subfigure}
\begin{subfigure}{\linewidth}
\centering
\figimg{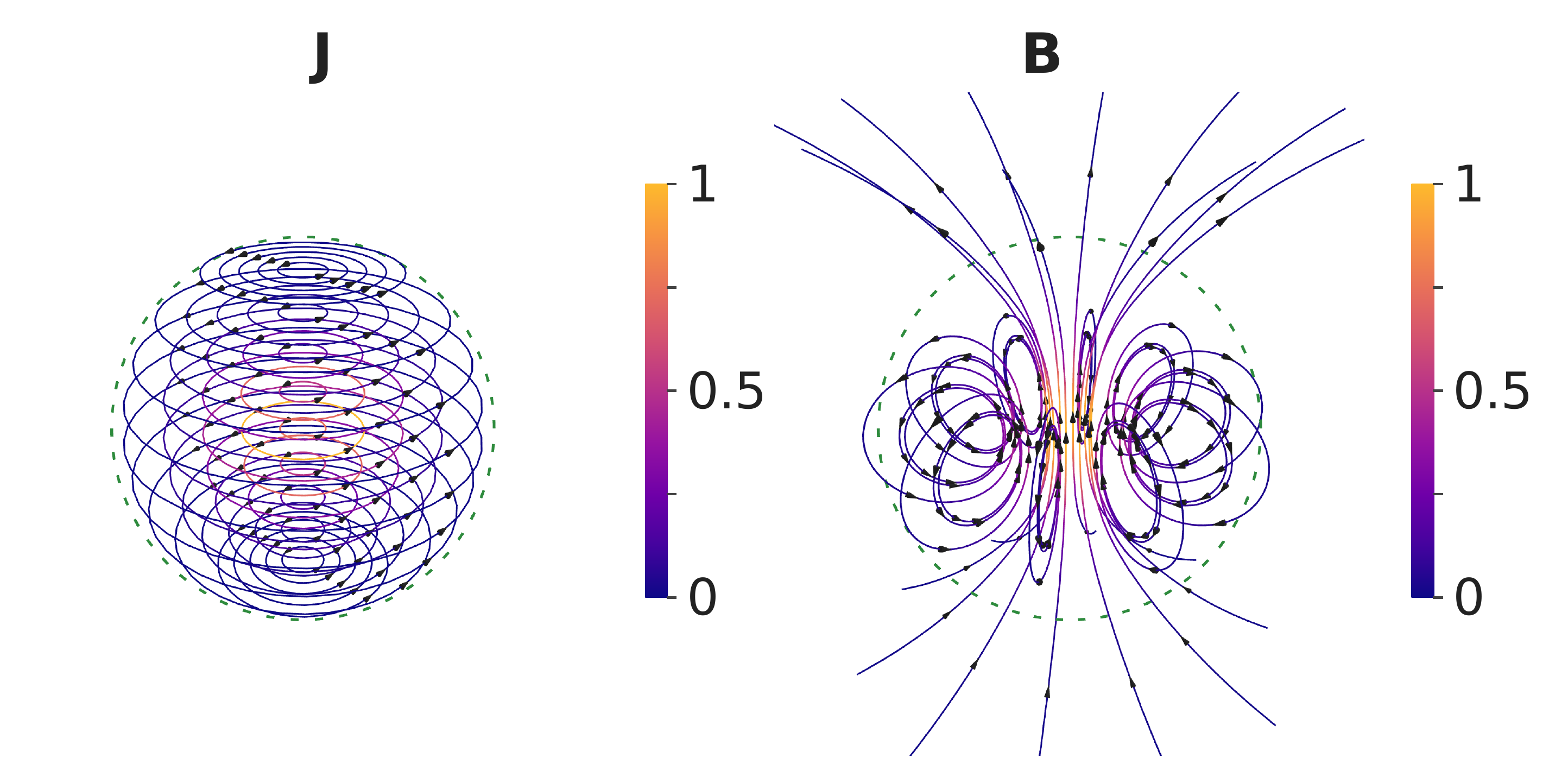}{0.97\linewidth}
\caption{}
\label{fig:ball_tor}
\end{subfigure}
\caption{Ball, leading eigencurrents of each family and their induced fields: (a) poloidal, $\tilde\lambda=-0.0205$; (b) toroidal, $\tilde\lambda=-0.0336$. Each is the axisymmetric member of its $\ell=1$ triplet. Each panel is scaled to its own maximum.}
\label{fig:ball_modes}
\end{figure}

\begin{figure}[tb]
\centering
\begin{subfigure}{\linewidth}
\centering
\figimg{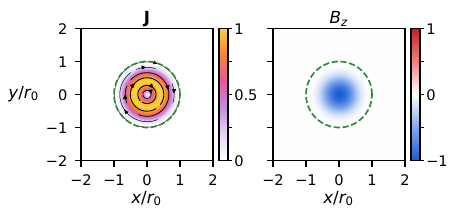}{0.97\linewidth}
\caption{}
\label{fig:disc_induced}
\end{subfigure}
\begin{subfigure}{\linewidth}
\centering
\figimg{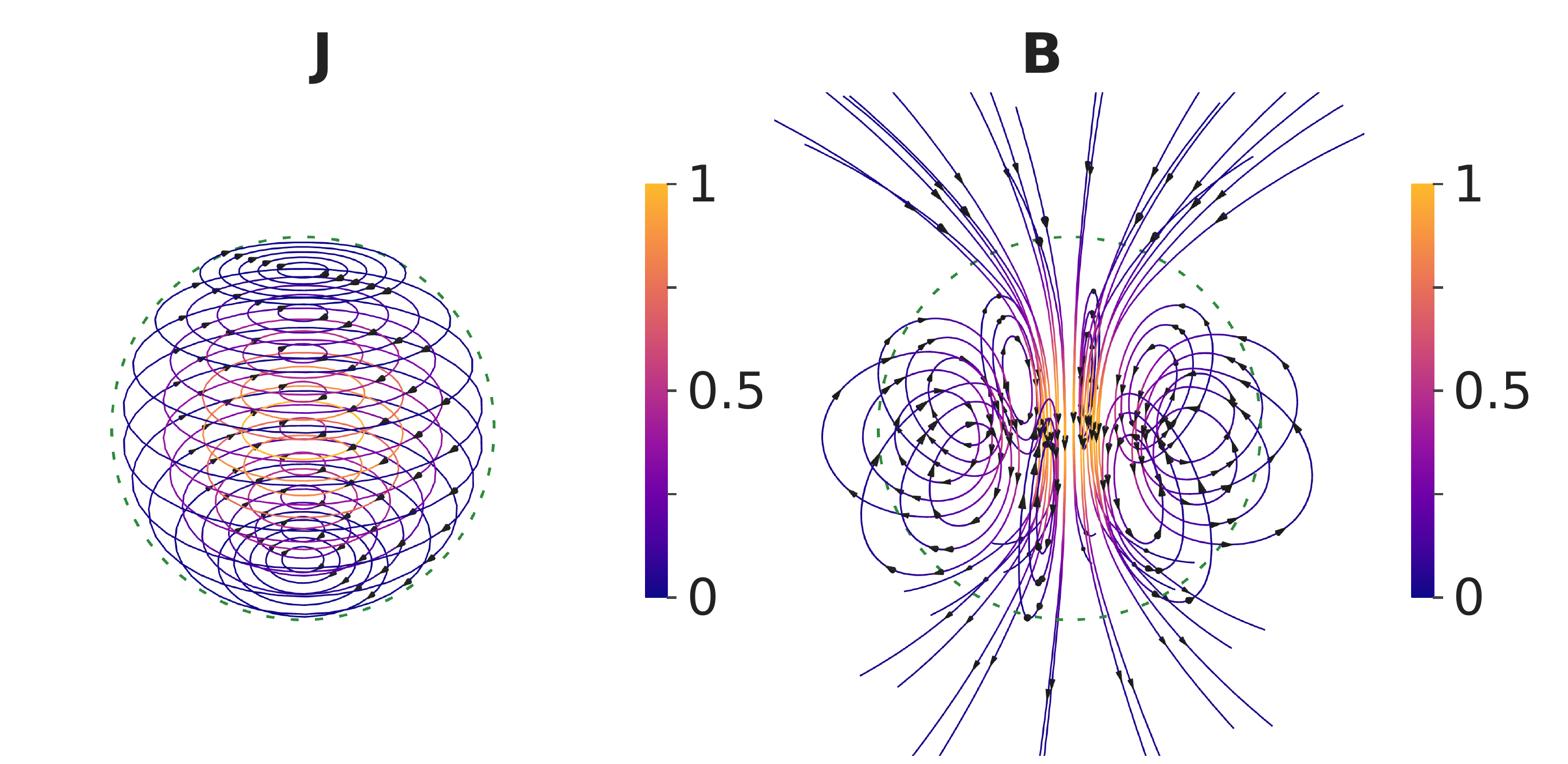}{0.97\linewidth}
\caption{}
\label{fig:ball_induced}
\end{subfigure}
\caption{Current and field induced by a uniform applied field $\mathbf B_{\rm ext}=B_0\hat{\mathbf z}$, each panel scaled to its own maximum: (a) disc, response confined entirely to the well; (b) ball, response producing an exterior dipole field.}
\label{fig:induced}
\end{figure}

\paragraph{Eigenmodes and uniform-field response.} Figures~\ref{fig:disc_trans}--\ref{fig:disc_long} show the leading two eigenmodes of each disc family, Figure~\ref{fig:ball_modes} shows the leading mode of each ball family, and Figure~\ref{fig:induced} shows the uniform-field response of both. All field figures show relative values; an eigenmode is defined only up to a constant factor. The in-plane and poloidal current families produce no exterior field (Proposition~\ref{thm:Bz}, \S\ref{sec:ball_families}), while the axial and toroidal current families can produce exterior multipole fields. Figure~\ref{fig:disc_long}(a) shows the leading eigenvector of the unconstrained axial-current calculation, illustrating the excluded $\ell=0$ sector (\S\ref{sec:admissibility}); panel (b) shows the second, admissible mode. Figure~\ref{fig:induced} illustrates the distinction between the two geometries: the response to the same applied field is confined to the well in the disc, but has an exterior dipole field in the ball, since its symmetric-gauge potential is in-plane in two dimensions and toroidal in three.

\begin{table}[htbp]
\centering
\caption{Current families and their associated magnetic
fields in the two geometries. An axial homogeneous applied
field couples exclusively to the upper channel in both
geometries.}
\label{tab:families}
\small
\begin{tabularx}{\linewidth}{@{}
    >{\centering\arraybackslash}X
    >{\centering\arraybackslash}X @{}}
\toprule
\textbf{Disc} & \textbf{Ball} \\
$D_{\infty h}$ & $K_h$ \\
\midrule
$\hat\Gamma^{\rm ip}$ & $\hat\Gamma^{\rm tor}$ \\[3pt]
In-plane current & Toroidal current \\
$\downarrow$ & $\downarrow$ \\
Axial magnetic field & Poloidal magnetic field \\
$\downarrow$ & $\downarrow$ \\
\textbf{Dark} & \textbf{Bright} \\
Confined to the disc & Exterior field possible \\
\midrule
$\hat\Gamma^{\rm ax}$ & $\hat\Gamma^{\rm pol}$ \\[3pt]
Axial current & Poloidal current \\
$\downarrow$ & $\downarrow$ \\
In-plane magnetic field & Toroidal magnetic field \\
$\downarrow$ & $\downarrow$ \\
\textbf{Bright} & \textbf{Dark} \\
Exterior field possible & Confined to the ball \\
\bottomrule
\end{tabularx}
\end{table}

\section{Comparison of the two geometries}
\label{sec:structure}

The comparison of the disc and the ball allows us to distinguish common properties of the magnetic response operator from those specific to the respective geometries.

In both systems, $\hat{\Gamma}$ separates into two families of eigenfields, one involving both diamagnetic and paramagnetic response and the other involving only diamagnetic response. This separation follows from the structure of the transition-current fields $\mathbf{j}_n$ and the symmetry of the ground-state density. The harmonic completion of the vector potential is a gradient in the first family and therefore induces no current, whereas it contributes to the response in the second family. In both geometries, the kernel consists exactly of the fields in the respective domain that vanish inside the well.

Rotational symmetry leads to a block-diagonal representation of the response operator in the angular indices. In the ball, the eigenvalues are independent of $m$, giving a multiplicity of at least $2\ell+1$ for each angular momentum sector. Furthermore, the harmonic completion in the axial and toroidal current families reduces to a rank-one correction within each angular block.

The distinction between the two families in their exterior fields has a magnetostatic origin. In the disc, an in-plane current generates an axial magnetic field satisfying $\nabla B_z=\mathbf 0$ in the connected exterior, where the decay condition implies $B_z=0$. In the ball, a poloidal current generates a toroidal magnetic field, which vanishes in the current-free exterior. The other family can generate exterior magnetic multipole fields in both geometries, although these also vanish if the corresponding multipole moment is zero. The hard-wall confinement ensures a strictly current-free exterior but is not essential for the symmetry-based family decomposition.

The axial-current sector of the disc requires additional consideration. A nonzero net axial current produces a magnetic field of infinite energy (Proposition~\ref{prop:Linf}), restricting the domain of the response operator through \eqref{eq:inplane_domain}. Furthermore, a constant axial vector potential $C\hat{\mathbf z}$ is curl-free and divergence-free but cannot be expressed as a gradient within the two-dimensional reduced space. The associated ambiguity is thus specific to the dimensional reduction and does not arise in the three-dimensional formulation.

A further result, independent of the particular symmetries of the two model systems, concerns the contribution of magnetic eigenfields to homogeneous applied fields. For spatially localized three-dimensional systems, we define the magnetic dipole moment of an eigencurrent by
\begin{equation}
    \mathbf m_i =
    \frac12\int_{\mathbb R^3}
    \mathbf r\times\mathbf J_i(\mathbf r)\,d^3r.
    \label{eq:eigenmoment}
\end{equation}
For $\mathbf A_{\rm ext}= \tfrac12\mathbf B_{\rm ext}\times\mathbf r$, the symmetry of $\hat J$ and \eqref{eq:eig_AJ} yield
\begin{align}
    \langle\mathbf B_i,\mathbf B_{\rm ind}\rangle
    &=\mu_0\langle\mathbf A_i,
        \hat J\mathbf A_{\rm ext}\rangle\nonumber\\
    &=\mu_0\lambda_i
        \langle\mathbf J_i,\mathbf A_{\rm ext}\rangle\nonumber\\
    &=\mu_0\lambda_i
        \overline{\mathbf m_i}\cdot\mathbf B_{\rm ext}.
    \label{eq:dipole_selection}
\end{align}
Thus, only eigenfields with nonvanishing magnetic dipole moments can contribute to the response to a homogeneous applied field. In the ball, these belong exclusively to the toroidal current family with $\ell=1$. This selection rule requires neither rotational symmetry nor hard-wall confinement, provided the currents are sufficiently localized. Conventional homogeneous-field molecular magnetic response theory therefore probes only the dipolar part of the magnetic response spectrum.

The conventional molecular magnetizability tensor $\boldsymbol{\chi}$, defined by $\mathbf m_{\rm ind}=\boldsymbol{\chi}\mathbf B_{\rm ext}$, can thus be expressed in terms of the magnetic eigenfields. For orthonormal eigenfields $\mathbf B_i$, \eqref{eq:dipole_selection} yields
\begin{equation}
    \boldsymbol{\chi}
    =\mu_0\sum_i\lambda_i
    \mathbf m_i\mathbf m_i^\dagger
    \label{eq:chi_spectral}
\end{equation}
provided the spectral expansion converges under the magnetic dipole pairing.

\section{Conclusion}
\label{sec:conclusion}

We have formulated the static orbital magnetic response of an electronic system to spatially varying magnetic fields in terms of a linear field-to-field operator. Using two exactly separable model systems, an electron confined to a disc and to a ball, we have demonstrated how its eigenvalues and eigenfields can be obtained. On the spaces of Proposition~\ref{prop:bounded}, the operator $\hat{\Gamma}$ is compact and self-adjoint, and its nonzero spectrum is discrete, with zero as the only possible accumulation point. The corresponding eigenfields provide a representation of the magnetic response in terms of intrinsic spatial response modes of the electronic system.

In both model systems, the symmetry allows a separation into two families of eigenfields, distinguished by whether their magnetic fields can be nonzero outside the well. An axial uniform applied field couples exclusively to the in-plane current family in the disc and to the toroidal current family in the ball. More generally, for spatially localized three-dimensional systems, coupling to a homogeneous magnetic field requires a nonvanishing magnetic dipole moment of the corresponding eigencurrent. Conventional homogeneous-field magnetic response theory thus probes only a subset of the magnetic response spectrum.

The present work provides a proof of principle for the spectral analysis of molecular magnetic response beyond homogeneous applied fields. While the particular family decomposition found here relies on the symmetries of the model systems, the operator formulation itself is not restricted to these geometries. Its numerical realization for molecular electronic structures would allow the identification and characterization of their intrinsic magnetic response modes, including those inaccessible to homogeneous magnetic perturbations.

\section*{Appendix}

\subsection*{Symmetry classification of the eigenfields}
\label{app:symmetry}

For an orthogonal transformation $R$ belonging to the point group of the system, the actions on polar and axial vector fields are, respectively,
\begin{align}
    U_R^{\rm p}\mathbf F(\mathbf r)
    &=R\mathbf F(R^{-1}\mathbf r),\\
    U_R^{\rm a}\mathbf F(\mathbf r)
    &=\det(R)R\mathbf F(R^{-1}\mathbf r).
\end{align}
The vector potential and current density are polar vectors, whereas the magnetic field is an axial vector. The curl and inverse-curl operators intertwine these two representations. For a nondegenerate ground state, the current-response operator commutes with the polar representation of the point group. On a symmetry-invariant field domain with the corresponding potential convention,
\begin{equation}
    \hat J U_R^{\rm p}=U_R^{\rm p}\hat J,
    \qquad
    \hat\Gamma U_R^{\rm a}=U_R^{\rm a}\hat\Gamma.
\end{equation}
The eigenfields can thus be classified according to the irreducible representations of the point group.

For the disc, considered as a translationally invariant cylinder, the point group is $D_{\infty h}$. Reflection in the $xy$-plane leaves the axial magnetic fields of the in-plane current family invariant and reverses the in-plane magnetic fields of the axial current family. Under inversion their respective parities are $(-1)^\ell$ and $(-1)^{\ell+1}$. For $\ell=0$, reflection in a plane containing the $z$-axis gives the magnetic fields of the in-plane and axial current families signs $-$ and $+$, respectively. The resulting symmetry types are
\begin{center}
\begin{tabular}{c c c c}
\toprule
$|\ell|$ & \shortstack{In-plane\\current} & \shortstack{Axial\\current} & Dimension \\
\midrule
$0$ & $\Sigma_g^-$ & $\Sigma_u^+$ & $1$ \\
$1$ & $\Pi_u$ & $\Pi_g$ & $2$ \\
$2$ & $\Delta_g$ & $\Delta_u$ & $2$ \\
$3$ & $\Phi_u$ & $\Phi_g$ & $2$ \\
$4$ & $\Gamma_g$ & $\Gamma_u$ & $2$ \\
$\vdots$ & $\vdots$ & $\vdots$ & $\vdots$ \\
\bottomrule
\end{tabular}
\end{center}
The $\Sigma_u^+$ sector has no admissible nonzero response eigenvalue (\S\ref{sec:admissibility}).

For the ball, the spherical point group is $K_h\equiv O(3)$. We use the spectroscopic symmetry labels $S$, $P$, $D$, $F$, $\ldots$ for angular indices $\ell=0,1,2,3,\ldots$, with the subscripts $g$ and $u$ denoting inversion parity. From \eqref{eq:MN_ball}, the vector basis functions satisfy $\mathbf T_n(-\mathbf r)=(-1)^\ell\mathbf T_n(\mathbf r)$ and $\mathbf P_n(-\mathbf r)=(-1)^{\ell+1}\mathbf P_n(\mathbf r)$. Since the magnetic field is axial, these are also the parities of the poloidal current family (toroidal magnetic field) and the toroidal current family (poloidal magnetic field), respectively. The symmetry types are therefore
\begin{center}
\begin{tabular}{c c c c}
\toprule
$\ell$ & \shortstack{Poloidal\\current} & \shortstack{Toroidal\\current} & Dimension \\
\midrule
$1$ & $P_u$ & $P_g$ & $3$ \\
$2$ & $D_g$ & $D_u$ & $5$ \\
$3$ & $F_u$ & $F_g$ & $7$ \\
$4$ & $G_g$ & $G_u$ & $9$ \\
$5$ & $H_u$ & $H_g$ & $11$ \\
$6$ & $I_g$ & $I_u$ & $13$ \\
$\vdots$ & $\vdots$ & $\vdots$ & $\vdots$ \\
\bottomrule
\end{tabular}
\end{center}
The dimension of each representation is $2\ell+1$. In both geometries, the two families belong to inequivalent irreducible representations for a given angular index, and the dimensions give the symmetry-required multiplicities of the eigenvalues. Accidental degeneracies may increase these multiplicities.

The classification generalizes to molecular point groups. A homogeneous magnetic field can couple only to irreducible representations contained in the axial-vector representation: $P_g$ for the ball and $\Sigma_g^-$ for the axial applied field considered in the disc. For spatially localized three-dimensional systems, this symmetry condition is necessary but not sufficient for a nonzero coupling, since the magnetic dipole moment of a symmetry-allowed eigenmode may vanish (see \eqref{eq:dipole_selection}).

\begin{proof}[Proof of Proposition~\ref{prop:validity}]
Write $\psi=\psi_0+\Psi^{(1)}+\cdots$ with $\Psi^{(1)}=\sum_{a\neq0}c_a\psi_a$ and $c_a=\langle\psi_a|\hat H^{(1)}|\psi_0\rangle/(E_0-E_a)$. Since $\nabla\cdot\mathbf A=0$, the product rule gives $\hat H^{(1)}\psi_0=-\tfrac{ie\hbar}{m}\,\mathbf A\cdot\nabla\psi_0$, so $|c_a|\le\tfrac{e\hbar}{m\Delta}|\langle\psi_a,\mathbf A\cdot\nabla\psi_0\rangle|$. Since $\{\psi_a\}$ is orthonormal, Bessel's inequality gives $\|\Psi^{(1)}\|^2=\sum_{a\neq0}|c_a|^2\le\bigl(\tfrac{e\hbar}{m\Delta}\bigr)^2\|\mathbf A\cdot\nabla\psi_0\|^2$. Finally, $|\mathbf A\cdot\nabla\psi_0|\le\|\nabla\psi_0\|_\infty|\mathbf A|$ pointwise by Cauchy--Schwarz, with $\nabla\psi_0$ bounded by \S\ref{sec:linear_response}.
\end{proof}

\begin{proof}[Proof of Proposition~\ref{prop:div_free}]
Since $(\nabla^2+\kappa_n^2)\psi_n=0$ for every $n$, $\nabla\cdot{\mathbf j}_a=\psi_a\nabla^2\psi_0-\psi_0\nabla^2\psi_a=(\kappa_a^2-\kappa_0^2)\psi_a\psi_0$, so the energy denominator in $\hat J_p\mathbf A$ cancels exactly, giving $\nabla\cdot(\hat J_p\mathbf A)=\tfrac{e^2}{m}\psi_0\sum_{a\neq0}\psi_a\langle{\mathbf j}_a,\mathbf A\rangle$. Integrating $\langle{\mathbf j}_a,\mathbf A\rangle$ by parts, using $\psi_0|_{\partial\Omega}=0$, gives $\langle{\mathbf j}_a,\mathbf A\rangle=2\langle\psi_a,\nabla\psi_0\cdot\mathbf A\rangle+\langle\psi_a,\psi_0\nabla\cdot\mathbf A\rangle$. Completeness of $\{\psi_a\}_{a\ge0}$ then gives $\sum_{a\neq0}\psi_a\langle{\mathbf j}_a,\mathbf A\rangle=2\nabla\psi_0\cdot\mathbf A+\psi_0\nabla\cdot\mathbf A-(2K_1+K_2)\psi_0$, with $K_1=\langle\psi_0,\nabla\psi_0\cdot\mathbf A\rangle$ and $K_2=\langle\psi_0,\psi_0\nabla\cdot\mathbf A\rangle$. Integrating $K_1$ by parts the same way gives $K_1=-\tfrac12K_2$, so $2K_1+K_2=0$. Hence $\nabla\cdot(\hat J_p\mathbf A)=\tfrac{e^2}{m}[\nabla(\psi_0^2)\cdot\mathbf A+\psi_0^2\nabla\cdot\mathbf A]$. Since $\hat J_d\mathbf A=-\tfrac{e^2}{m}\psi_0^2\mathbf A$, directly $\nabla\cdot(\hat J_d\mathbf A)=-\tfrac{e^2}{m}[\nabla(\psi_0^2)\cdot\mathbf A+\psi_0^2\nabla\cdot\mathbf A]$, the negative of the above, so the two cancel.
\end{proof}

\begin{proof}[Proof of Proposition~\ref{prop:nonpos}]
Let first $\mathbf A$ be real and smooth with compact support in $\Omega$. For every smooth $\psi$ with compact support in $\Omega$, the diamagnetic inequality \cite[Thm.~7.21]{LiebLoss2001} follows, where $\psi\neq0$, from
\[
\nabla|\psi|=\operatorname{Re}\!\left[
\frac{\overline\psi}{|\psi|}
\left(\nabla+i\frac{e}{\hbar}t\mathbf A\right)\psi\right].
\]
Consequently $|\nabla|\psi||\le|(\nabla+i\tfrac{e}{\hbar}t\mathbf A)\psi|$ almost everywhere (the weak gradient of $|\psi|$ vanishes almost everywhere on its zero set), hence $\langle|\psi|,\hat H_0|\psi|\rangle\le\langle\psi,\hat H[t\mathbf A]\psi\rangle$. Since $|\psi|$ has compact support in $\Omega$, smoothing it with a narrow kernel \cite[Thm.~2.16]{LiebLoss2001} gives admissible trial functions that converge to it together with their gradients, so the variational principle gives $E[t\mathbf A]\ge E[\mathbf 0]=E_0$ for every $t\in\mathbb R$, as in \cite{Simon1976}. By \eqref{eq:E2}, $E[t\mathbf A]-E_0=t^2E^{(2)}[\mathbf A]+O(t^4)$, where $E^{(2)}[\mathbf A]$ does not depend on $t$. Dividing by $t^2$ and letting $t\to0$ gives $E^{(2)}[\mathbf A]\ge0$, which by \eqref{eq:Jd_op} and \eqref{eq:Jp_op} reads
\begin{equation*}
  \tfrac12\bigl(\tfrac{e\hbar}{m}\bigr)^2\sum_{a\neq0}\frac{|\langle\mathbf j_a,\mathbf A\rangle|^2}{E_a-E_0}\le\tfrac{e^2}{m}\|\psi_0\mathbf A\|^2 .
\end{equation*}
For real $\mathbf A\in L^2(\Omega)^3$, take such $\mathbf A_k\to\mathbf A$ in $L^2(\Omega)$. Then $\langle\mathbf j_a,\mathbf A_k\rangle\to\langle\mathbf j_a,\mathbf A\rangle$ for each $a$ and $\|\psi_0\mathbf A_k\|\to\|\psi_0\mathbf A\|$, so the inequality holds for $\mathbf A$ by Fatou's lemma for the sum. For complex $\mathbf A$, apply it to the real and imaginary parts: the cross terms cancel, since $\hat J$ is symmetric and, being the derivative $-\delta E/\delta\mathbf A$ of a real energy, maps real fields to real fields. For $\mathbf A=\BS\mathbf B_i$, \eqref{eq:E2_form} then gives $-\tfrac{1}{2\mu_0}\lambda_i\|\mathbf B_i\|^2\ge0$, hence $\lambda_i\le0$.
\end{proof}

\begin{proof}[Proof of Proposition~\ref{prop:bounded}]
By \eqref{eq:Jd_op}, \eqref{eq:Jp_op} and Proposition~\ref{prop:nonpos}, $0\le-\langle\mathbf A,\hat J\mathbf A\rangle\le\tfrac{e^2}{m}\|\psi_0\mathbf A\|^2$, and Cauchy--Schwarz for this form gives $|\langle\mathbf A',\hat J\mathbf A\rangle|\le\tfrac{e^2}{m}\|\psi_0\mathbf A'\|\,\|\psi_0\mathbf A\|$. With $\|\mathbf G\|=\sup_{\|\mathbf F\|=1}|\langle\mathbf F,\mathbf G\rangle|$ and the symmetry of $\BS$,
\begin{equation}\label{eq:Gamma_bound}
  \|\hat\Gamma\mathbf B\|=\mu_0\sup_{\|\mathbf F\|=1}|\langle\BS\mathbf F,\hat J\BS\mathbf B\rangle|
  \le\mu_0\tfrac{e^2}{m}\,C_0^2\,\|\mathbf B\| ,
\end{equation}
provided $\|\psi_0\BS\mathbf G\|\le C_0\|\mathbf G\|$. For $d=3$, bound the kernel of \eqref{eq:BS} by $K=1/(4\pi|\mathbf z|^2)$ and split it at $|\mathbf z|=r_0$. Since $\int_{|\mathbf z|<r_0}K=r_0$, Cauchy--Schwarz with weight $K$ bounds the near part by $r_0\|\mathbf G\|$ in norm; since $\int_{|\mathbf z|\ge r_0}K^2=1/(4\pi r_0)$, the far part is at most $\|\mathbf G\|/\sqrt{4\pi r_0}$ pointwise, and $\|\psi_0\|=1$. Hence $C_0=r_0\|\psi_0\|_\infty+1/\sqrt{4\pi r_0}$. For $d=2$, $K=1/(2\pi|\mathbf z|)$ is not square integrable at infinity, and $\BS\mathbf B$ need not exist. Let first $\mathbf B$ vanish outside a bounded set, and take a disc $D_R\supset\Omega$. Then $\hat J\BS\mathbf B=\hat J\BS(\mathbf 1_{D_R}\mathbf B)$, since the difference is in-plane, curl-free and divergence-free on $D_R$, hence a gradient there, and drives no current (Proposition~\ref{prop:gauge}). On $\Omega$ only $|\mathbf z|<2R$ enters, with $\int_{|\mathbf z|<2R}K=2R$, so $C_0=2R\|\psi_0\|_\infty$. The output is the field of an in-plane current in $\Omega$, axial and zero outside $D_R$ by the argument of Proposition~\ref{thm:Bz}, so $\mathbf F$ may be taken supported in $D_R$. Self-adjointness follows from the symmetry of $\langle\BS\mathbf F,\hat J\BS\mathbf B\rangle$ in $\mathbf F$ and $\mathbf B$. For $d=2$, fields that vanish outside a bounded set are dense among axial fields in $L^2_\sigma$, so $\hat\Gamma$ extends uniquely by continuity to a bounded operator on all of them, and the symmetry, hence self-adjointness, carries over.
\end{proof}

\begin{proof}[Proof of Proposition~\ref{prop:compact}]
Let $T\mathbf G:=\psi_0\BS\mathbf G$ for $d=3$, and $T\mathbf G:=\psi_0\BS(\mathbf 1_{D_R}\mathbf G)$ for axial $\mathbf G$ in $d=2$, with $\psi_0$ extended by zero outside $\Omega$. In \eqref{eq:Gamma_bound}, the Cauchy--Schwarz bound with $\mathbf A'=\BS\mathbf F$ and $\mathbf A=\BS\mathbf B$ gives $\|\hat\Gamma\mathbf B\|\le\mu_0\tfrac{e^2}{m}\sup_{\|\mathbf F\|=1}\|\psi_0\BS\mathbf F\|\,\|\psi_0\BS\mathbf B\|$. With $\|\psi_0\BS\mathbf F\|\le C_0$ this is $\|\hat\Gamma\mathbf B\|\le\mu_0\tfrac{e^2}{m}C_0\|T\mathbf B\|$. For $d=2$, where $\BS\mathbf B$ is replaced by $\BS(\mathbf 1_{D_R}\mathbf B)$ as in that proof, this holds first for $\mathbf B$ vanishing outside a bounded set, and then for all axial $\mathbf B$ by continuity. If $T$ is compact, every bounded sequence $(\mathbf B_n)$ has a subsequence along which $(T\mathbf B_n)$ converges, and then $(\hat\Gamma\mathbf B_n)$ is a Cauchy sequence. So it suffices to show that $T$ is compact. We split the kernel at $|\mathbf z|=\varepsilon$, as in the proof of Proposition~\ref{prop:bounded}. Since $\int_{|\mathbf z|<\varepsilon}K=\varepsilon$ in both dimensions, the near part of $T$ has norm at most $\varepsilon\|\psi_0\|_\infty$. The kernel of the far part is bounded by $|\psi_0(\mathbf r)|\,K(\mathbf r-\mathbf r')$ with $|\mathbf r-\mathbf r'|\ge\varepsilon$. For $d=3$, the square of this bound has integral $\|\psi_0\|^2\int_{|\mathbf z|\ge\varepsilon}K^2=1/(4\pi\varepsilon)$. For $d=2$, $\mathbf r'\in D_R$ and $K\le1/(2\pi\varepsilon)$, so the integral is at most $R^2/(4\pi\varepsilon^2)$. The far part is therefore a Hilbert--Schmidt operator, hence compact. As $\varepsilon\to0$ it tends to $T$ in norm, so $T$ is compact as well \cite[Ch.~VI]{ReedSimon1980}.
\end{proof}

\begin{proof}[Proof of Proposition~\ref{prop:gauge_conv}]
For the disc and the ball, $\psi_0>0$ inside $\Omega$, so $\mathbf j_a=-\psi_0^2\nabla(\psi_a/\psi_0)$ there. Let $c_a:=\langle\mathbf j_a,\mathbf A\rangle/(E_a-E_0)$, $\phi:=\sum_{a\neq0}c_a\psi_a$, and $E_*:=\min_{a\neq0}E_a>E_0$. Integration by parts with $\psi_a|_{\partial\Omega}=0$ gives $\langle\nabla\psi_a,\nabla\psi_b\rangle=\tfrac{2m}{\hbar^2}E_a\delta_{ab}$, and $E_a/(E_a-E_0)\le E_*/(E_*-E_0)$, so
\begin{equation*}
  \|\nabla\phi\|^2=\tfrac{2m}{\hbar^2}\sum_{a\neq0}E_a|c_a|^2\le\tfrac{2m}{\hbar^2}\,\tfrac{E_*}{E_*-E_0}\sum_{a\neq0}\frac{|\langle\mathbf j_a,\mathbf A\rangle|^2}{E_a-E_0},
\end{equation*}
where the sum is at most $\tfrac{2m}{\hbar^2}\|\psi_0\mathbf A\|^2$ by Proposition~\ref{prop:nonpos} with \eqref{eq:Jd_op} and \eqref{eq:Jp_op}. Hence the series for $\phi$ converges together with its gradient, and \eqref{eq:Jp_op} sums to $\hat J_p\mathbf A=\tfrac12(\tfrac{e\hbar}{m})^2(\phi\nabla\psi_0-\psi_0\nabla\phi)=-\tfrac12(\tfrac{e\hbar}{m})^2\psi_0^2\nabla(\phi/\psi_0)$. With \eqref{eq:Jd_op},
\begin{equation*}
  \hat J\mathbf A=-\tfrac{e^2}{m}\,\psi_0^2\Bigl(\mathbf A+\tfrac{\hbar^2}{2m}\nabla\tfrac{\phi}{\psi_0}\Bigr),
\end{equation*}
so $\hat J\mathbf A=\mathbf 0$ gives $\mathbf A=\nabla u$ with $u=-\tfrac{\hbar^2}{2m}\phi/\psi_0$.
\end{proof}

\begin{proof}[Proof of Proposition~\ref{prop:hom_general}]
The $\ell=0$ divergence-free radial field is proportional to $r^{-2}\hat{\mathbf r}$; regularity at the origin or the exterior zero-flux condition excludes it. For $\ell\ge1$, expand $\mathbf A$ in each block $(\ell,m)$ as $\rho(r)\mathbf Y_{\ell m}+g(r)\boldsymbol{\Psi}_{\ell m}+h(r)\boldsymbol{\Phi}_{\ell m}$. The toroidal term is divergence-free for any $h$, while
\begin{equation}
    \nabla\cdot\bigl(\rho\mathbf Y_{\ell m}+g\boldsymbol{\Psi}_{\ell m}\bigr)
    =\Bigl[\frac1{r^2}(r^2\rho)'-\frac{\sqrt{\ell(\ell+1)}}r g\Bigr]Y_\ell^m
\end{equation}
ties $g$ to $\rho$, leaving $\rho$ and $h$ as the two free radial functions. The vector Laplacian preserves each $(\ell,m)$ sector and the toroidal/poloidal split, so substituting into $\nabla^2\mathbf A=\mathbf 0$ gives independent Euler equations for $h$ and $\rho$, with solutions $h=\gamma r^\ell+\tilde\gamma r^{-(\ell+1)}$ and $\rho=\delta r^{\ell-1}+\tilde\delta r^{-(\ell+2)}$. Regularity at the origin removes the negative powers, and for $\rho=\delta r^{\ell-1}$ the tie above gives $g=\delta r^{\ell-1}\sqrt{(\ell+1)/\ell}$, so
\begin{equation}
    \rho\mathbf Y_{\ell m}+g\boldsymbol{\Psi}_{\ell m}=\frac\delta\ell\nabla\bigl(r^\ell Y_\ell^m\bigr),
\end{equation}
a pure gradient. Decay at infinity instead removes the positive powers, giving the exterior branch. The zero-flux condition is automatic for the globally divergence-free potentials considered here.
\end{proof}

\section*{Acknowledgements}

The authors thank Stanislav Komorovsk\'y, Florian Lemken, and James R. Asher for fruitful discussions and valuable comments on the theoretical concepts developed in this work.

The authors acknowledge the award of the Austrian Science Fund (FWF) project [10.55776/PAT2889026], under which this line of research will be continued. For open access purposes, the authors have applied a CC BY public copyright license to any author-accepted manuscript version arising from this submission.

\section*{Author contributions}

R.~J.~F. Berger conceived the original idea of magnetic eigenfields and developed the general theoretical framework. E.~Faghihifar developed the analytical treatment of the model systems, implemented the numerical methods, performed the calculations, and prepared the figures. Both authors contributed to the mathematical analysis, interpretation of the results, and preparation of the manuscript.

\section*{Declaration of AI assistance}

During the development of this work, R.~J.~F. Berger used ChatGPT (OpenAI) as an interactive research assistant for the exploration of mathematical and physical concepts, the development of theoretical arguments and conjectures, the examination of derivations and proofs, literature research, and manuscript preparation. E.~Faghihifar used Claude (Anthropic) in a similar way, for developing and checking derivations and proofs, searching the literature, discussing the rigor of the arguments, implementing the numerical methods, preparing the figures, and drafting and editing the text. The authors take full responsibility for the scientific content of this work.

\bibliographystyle{unsrt}
\bibliography{references}

\end{document}